\documentclass[11pt,a4paper]{article}
\usepackage{xcolor}
\usepackage[T1]{fontenc}\usepackage{lmodern,microtype}
\usepackage[margin=24mm]{geometry}\usepackage{amsmath,amssymb,bm,slashed,graphicx,booktabs,cite,authblk,float,hyperref}
\hypersetup{hidelinks,pdftitle={Pair Conversion of Subthreshold Dark Photons in Matter}}
\ifdefined\XeTeXversion\fi

\newcommand{\acknowledgments}{\section*{Acknowledgments}}
\title{Pair Conversion of Subthreshold Dark Photons in Matter}
\author[1]{Yeong Gyun Kim\thanks{E-mail: ygkim@gnue.ac.kr}}
\author[2]{Kang Young Lee\thanks{Corresponding author. E-mail: kylee.phys@gnu.ac.kr}}
\author[3]{Soo-hyeon Nam\thanks{Corresponding author. E-mail: glvnsh@gmail.com}}
\affil[1]{Department of Science Education, Gwangju National University of Education, Gwangju, 61204, Korea}
\affil[2]{Department of Physics Education and Research Institute of Natural Science, Gyeongsang
National University, Jinju, 52828, Korea}
\affil[3]{The Institute of Basic Science, Korea University, Seoul, 02841, Korea}
\date{}
\begin{document}\maketitle
\begin{abstract}
We calculate the matter-induced conversion $A'Z\to e^+e^-Z$ of a kinetically mixed dark photon below the vacuum pair threshold, retaining the full mass dependence in a polarization-resolved screened-Born calculation. Momentum transfer to a nucleus allows an energetic, long-lived dark photon to produce a visible electron--positron pair in detector material even when the corresponding vacuum decay is forbidden. As the dark-photon mass approaches $2m_e$, the transverse conversion cross section substantially exceeds earlier estimates based on rescaling the real-photon cross section, even at incident energies $E\gg m_{A'}$. At LSND, the spectrum-folded interaction rate for pair conversion can exceed that for dark Compton scattering by more than an order of magnitude near threshold, assuming a purely transverse incident flux and full energy containment in both channels. This motivates a reanalysis that includes the pair channel omitted from the earlier recast. For the tungsten target of SND@LHC, we estimate that a substantial enhancement over the rescaled real-photon Born prediction survives Landau--Pomeranchuk--Migdal (LPM) suppression.
\end{abstract}

\section{Introduction}
The particle nature of dark matter remains unknown \cite{BertoneHooperSilk}.
Dark matter may be electrically neutral and still carry charge under a new Abelian gauge
symmetry \cite{EssigSnowmass,DarkSectors2016}. The gauge boson of such a symmetry,
the dark photon $A'$, can mediate interactions between dark matter and Standard Model (SM)
particles because its field strength mixes with the SM hypercharge field strength through a
renormalizable kinetic-mixing portal \cite{Okun,Holdom,DPReview,CaputoEssig2026}.
A small mixing parameter $\epsilon$ arises naturally when it is generated by loops of heavy
particles charged under both gauge groups \cite{Holdom}. At energies well below the
electroweak scale, this mixing induces a coupling of strength $\epsilon e$ to the
electromagnetic current, allowing dark photons both to mediate dark-matter scattering
\cite{deNivervillePospelovRitz} and to be produced directly in electromagnetic transitions
independently of the cosmic dark-matter abundance \cite{BatellPospelovRitz}.
Light dark photons have therefore been searched for extensively in fixed-target, beam-dump,
and collider experiments, complemented by astrophysical and cosmological probes
\cite{BjorkenEssig,Caputo2021,Beacham2019,AntelFIPs}. The far-forward region of the Large Hadron Collider (LHC)
offers additional opportunities for such searches \cite{FASEROrigin,SNDJINST,FPFReport}.
In particular, the FASER Collaboration has searched for $A'\to e^+e^-$ decays in the
above-threshold mass region \cite{FASERDarkPhoton2024}.

Neutral pions produced abundantly at proton accelerators can decay
through $\pi^0\to\gamma A'$ \cite{BatellPospelovRitz} even for
$m_{A'}<2m_e\simeq1.022$ MeV, where the tree-level decay $A'\to e^+e^-$ is
kinematically forbidden. In the absence of open dark-sector decay channels, the leading
visible decay is the electron-loop process $A'\to3\gamma$, whose width is highly suppressed
\cite{McDermott}. At small mixing, a boosted subthreshold dark photon therefore typically
traverses laboratory experiments without decaying.

In the minimal kinetically mixed model, the phenomenological recast of data from
the Liquid Scintillator Neutrino Detector (LSND) plays an important role in
closing the intermediate-mixing region between the constraints from the
supernova SN1987A and the electron anomalous magnetic moment $a_e$
\cite{PospelovTsai,ChangSN,HardyLasenby}. Cosmological observations impose further stringent
constraints under a standard thermal history \cite{Caputo2026,XuZhou2026}. Independent laboratory
tests nevertheless remain valuable, particularly when they probe different energy regimes and
involve different experimental systematics.

Because a subthreshold dark photon rarely decays in flight, its
laboratory detection relies mainly on interactions with the detector material. Besides
Compton-like absorption on atomic electrons, $A'e^-\to\gamma e^-$, also called dark
Compton scattering \cite{PospelovTsai}, a nuclear target makes the electron--positron
final state accessible again: an energetic dark photon can convert into an $e^+e^-$ pair
in the Coulomb field of a nucleus of charge $Ze$,
\begin{equation}
 A'+Z\to e^++e^-+Z.
 \label{eq:process}
\end{equation}
This is the dark-photon analogue of Bethe--Heitler pair production
\cite{BetheHeitler}, which dominates the interaction of high-energy photons with matter
\cite{Tsai}. Since the conversion cross section grows with nuclear charge, process~\eqref{eq:process}
provides a natural detection channel for energetic, long-lived dark photons in dense
targets \cite{SNDpaper}. Because the heavy nucleus absorbs the recoil momentum with
little energy transfer, the $e^+e^-$ pair carries nearly all of the incident energy.
At the tens-of-MeV energies relevant to LSND, ordinary photons in mineral oil undergo
pair production on carbon and Compton scattering on atomic electrons at comparable rates
\cite{XCOM}, so the two dark-photon channels can compete at the interaction-rate level
even for $m_{A'}\ll 2m_e$. Nuclear-field pair conversion was, however, not included in
the detector-channel analysis of the existing LSND recast \cite{PospelovTsai}.

In our previous proposal for forward dark-photon detection with
the Scattering and Neutrino Detector at the LHC (SND@LHC)
\cite{SNDpaper}, we estimated the conversion cross section for a transverse $A'$
by rescaling the real-photon cross section at the same incident energy $E$,
\begin{equation}
 \sigma_T(A'Z\to e^+e^-Z)\simeq\epsilon^2\sigma(\gamma Z\to e^+e^-Z).
 \label{eq:naive}
\end{equation}
In an analysis of CMS data, Yao used the same rescaling to model
pair conversion in detector material for sub-MeV dark photons radiated from muons
\cite{Yao2023CMS}. While this rescaling reproduces the massless limit as
$m_{A'}\to0$, a small ratio $m_{A'}/E\ll1$ does not by itself guarantee the validity
of Eq.~\eqref{eq:naive}. In pair production by virtual photons, the invariant square $k^2$
of the incident photon's four-momentum enters the electron propagators even at high energy
\cite{IvanovMelnikov}. For an on-shell dark photon, $k^2=M^2$ with $M\equiv m_{A'}$.
In the high-energy reduction, this dependence appears through the electron-propagator
scale $a(x)=m_e^2-M^2x(1-x)$, where $x$ is the positron energy fraction. This
scale becomes small near the $e^+e^-$ threshold for nearly equal energy sharing,
strongly enhancing pair conversion even when $M/E\ll1$. The same mass dependence
reduces the longitudinal momentum transferred to the nucleus, so that the
pair forms over a longer distance. Moreover, in dense matter at high energies,
multiple Coulomb scattering along the pair-formation length modifies the conversion
rate through the Landau--Pomeranchuk--Migdal (LPM) effect
\cite{LandauPomeranchuk,Migdal,KleinLPM}. Related problems include LPM effects in
thermal dilepton production \cite{AGMZ2002,Suryanarayana} and in the thermalization
of dark QED \cite{CleryKimusTytgat2026},
as well as the effect of multiple Coulomb scattering on dark-sector
fluxes from electromagnetic cascades \cite{BlinovCascade}. To our knowledge, however, a dedicated
polarization-resolved finite-energy screened-Born calculation of nuclear-field pair
conversion for an incident on-shell dark photon below the vacuum $e^+e^-$ threshold
has not previously been presented.

The central question of this paper is when the approximation in Eq.~\eqref{eq:naive} fails and how much that failure changes the predicted pair-conversion rates. To address it, we derive the finite-energy cross sections for process~\eqref{eq:process} for transverse and longitudinal polarizations of an incident on-shell $A'$ below the vacuum pair threshold, retaining the full mass dependence in a screened Born approximation. We then apply the result to two experimental settings with very different incident energies. For LSND, we examine how the enhancement of the transverse pair-conversion cross section on carbon over the rescaled real-photon prediction varies with incident energy. We also compare the spectrum-folded rates for pair conversion on carbon and total dark Compton scattering on atomic electrons. For SND@LHC, we use a phenomenological extension of Migdal's treatment to estimate how medium suppression affects both the attenuation of the forward dark-photon flux in the upstream rock and its conversion in the tungsten target.

The remainder of this paper is organized as follows.
Section~\ref{sec:pair} presents the calculation of the conversion cross section and its range of
applicability. Section~\ref{sec:applications} discusses the implications for LSND and SND@LHC.
Section~\ref{sec:conclusions}
summarizes our conclusions. Appendices~\ref{app:norm}--\ref{app:lsndrobust} give supporting derivations and
numerical checks.

\section{Pair conversion of a subthreshold dark photon}
\label{sec:pair}

\subsection{Kinematics and screened external field}
We consider the process
\begin{equation}
 A'(k,\lambda)+Z(P)\longrightarrow e^-(p_-)+e^+(p_+)+Z(P'),
 \label{eq:reaction}
\end{equation}
where $k^\mu=(E,\mathbf{k})$ is the incident dark-photon four-momentum,
$k^2=M^2$ with $M\equiv m_{A'}$, $\lambda$ labels its physical polarization,
$p_-^\mu$ and $p_+^\mu$ are the electron and positron four-momenta, with $p_\pm^\mu=(E_\pm,\mathbf p_\pm)$, and $P^\mu$ and
$P'^\mu$ denote the initial and final target momenta. We use the metric
$g^{\mu\nu}={\rm diag}(1,-1,-1,-1)$ and natural units $\hbar=c=1$.

For a heavy target nucleus of mass $m_N$, the nuclear recoil energy is negligible compared with the
incident energy. In the static-source approximation adopted throughout the single-atom calculation, the
target is treated as an external field and its recoil energy is neglected, so that the momentum transfer
\begin{equation}
 q^\mu=P'^\mu-P^\mu=k^\mu-p_-^\mu-p_+^\mu
\end{equation}
has $q^0=0$. A physical finite-mass nucleus would instead have a recoil energy
$q^0\simeq\mathbf q^2/(2m_N)$; this correction is omitted here. Thus $E=E_++E_-$ exactly within
the static-source approximation, while momentum conservation reads
$\mathbf k=\mathbf p_++\mathbf p_-+\mathbf q$. This momentum transfer to the target is what permits
pair production even for $M<2m_e$.

Atomic screening is modeled by a single-scale screened Coulomb (Yukawa-type) potential
\begin{equation}
 V(\mathbf q)=\frac{4\pi Z\alpha}{\mathbf q^2+\mu^2},
 \qquad
 \mu=\frac{m_e Z^{1/3}}{111},
 \label{eq:screen}
\end{equation}
where $Z$ is the nuclear charge number and $\alpha=e^2/(4\pi)$ is the fine-structure constant. The scale $\mu$ is the inverse of the conventional Thomas--Fermi
atomic length $a_{\rm TF}=111Z^{-1/3}/m_e$ used in high-energy pair-production calculations
\cite{Tsai}. Physically, $\mu$ is the momentum below which the nuclear Coulomb field is screened by
the atomic electrons, while $\mu^{-1}$ characterizes the corresponding screening length. The
single-scale form is adopted here as an approximation to the elastic atomic form factor. The
calculation is therefore performed in a screened, static, single-atom Born approximation rather than
as an all-orders treatment of propagation through bulk matter.

\subsection{Born amplitude, Ward identity, and physical polarization}
The interaction after diagonalization of the kinetic terms is
\begin{equation}
 {\cal L}_{\rm int}=\epsilon e A'_\mu J^\mu_{\rm em},
\end{equation}
where $J^\mu_{\rm em}$ is the electromagnetic current.
At leading order, the process is described by the two Bethe--Heitler diagrams, in which the exchanged
Coulomb photon couples to the electron or positron line. Since the nucleus is treated as a static
Coulomb source, only the time component of the external electromagnetic potential is retained:
$A_{\rm ext}^\mu=(A^0,\mathbf 0)$. The Coulomb-field vertex on the fermion line therefore reduces to
$\gamma^0$, whereas $\gamma^\mu$ denotes the incident-$A'$ vertex. For an incident polarization
vector $\varepsilon^\mu(k,\lambda)$,
\begin{equation}
 \mathcal{A}_\lambda=
 \epsilon e\,V(\mathbf q)\,\varepsilon_\mu(k,\lambda)J^\mu ,
 \label{eq:bornM}
\end{equation}
with
\begin{equation}
 J^\mu=\bar u(p_-)\Bigg[\gamma^\mu\frac{\slashed p_- -\slashed k+m_e}{(p_--k)^2-m_e^2}\gamma^0
 +\gamma^0\frac{\slashed k-\slashed p_++m_e}{(k-p_+)^2-m_e^2}\gamma^\mu\Bigg]v(p_+).
 \label{eq:current}
\end{equation}
The sum of the two diagrams satisfies
\begin{equation}
 k_\mu J^\mu=0.
 \label{eq:ward}
\end{equation}
This transversality is the relevant Ward identity. It implies that terms proportional to
$k_\mu k_\nu/M^2$ drop out when the full massive-vector polarization sum is contracted with the
current, allowing the metric part to be used in an inclusive polarization sum. It does \emph{not}
imply that a physical longitudinal massive-vector state gives zero amplitude.

Choosing the beam along the $z$ axis, $k^\mu=(E,0,0,\kappa)$ with
$\kappa=\sqrt{E^2-M^2}$, two transverse polarization vectors can be chosen as
\begin{equation}
 \varepsilon_x^\mu=(0,1,0,0),\qquad
 \varepsilon_y^\mu=(0,0,1,0),
\end{equation}
while the unit-normalized longitudinal state is
\begin{equation}
 \varepsilon_L^\mu=\frac{1}{M}(\kappa,0,0,E).
 \label{eq:longpol}
\end{equation}
They obey $k\cdot\varepsilon_\lambda=0$ and
$\varepsilon_\lambda^2=-1$. We define
\begin{equation}
 \sigma_T\equiv\frac{\sigma(\varepsilon_x)+\sigma(\varepsilon_y)}{2},
 \qquad
 \sigma_L\equiv\sigma(\varepsilon_L).
 \label{eq:sigmapol}
\end{equation}
The ratio $\sigma_L/\sigma_T$ characterizes the relative conversion response to incident
longitudinal and transverse polarization states. It should not be interpreted as the longitudinal
polarization fraction of a produced dark-photon beam, which depends separately on the production
mechanism.

\subsection{Exact finite-energy cross section and high-energy reduction}
We use three levels of description for complementary purposes. The exact finite-energy result is
required for the LSND application, while its finite-$E$ high-energy reduction makes the mass-dependent
structure responsible for the threshold enhancement transparent and provides a direct check against
the exact calculation. The subsequent strict $E\to\infty$ limit supplies the asymptotic Born input
appropriate to SND@LHC energies. We therefore begin with the exact finite-energy result before
making a high-energy expansion. Define the lepton current tensor, summed over the final electron
and positron spins,
\begin{equation}
 T^{\mu\nu}\equiv\sum_{\text{final }e^\pm\text{ spins}}J^\mu J^{\nu *}.
\end{equation}
For the polarization basis above, the transverse and longitudinal weights are
\begin{equation}
 T_T=\frac{T^{11}+T^{22}}{2},\qquad
 T_L=\frac{M^2}{E^2}T^{33}.
 \label{eq:Tweights}
\end{equation}
Since the two transverse polarization vectors select the $T^{11}$ and $T^{22}$ components, respectively,
averaging over the two physical transverse states gives the first relation. For the longitudinal
state, $\varepsilon_L\cdot J=(\kappa J^0-EJ^3)/M$; using the Ward identity
$EJ^0-\kappa J^3=0$ gives $\varepsilon_L\cdot J=-(M/E)J^3$ and hence the second relation.

Define the positron and electron energy fractions
\begin{equation}
 x\equiv\frac{E_+}{E},\qquad y\equiv\frac{E_-}{E}=1-x,
 \label{eq:xydef}
\end{equation}
where $x+y=1$ follows from energy conservation in the static-source approximation. Within the
static-source screened Born model, the fully normalized finite-energy cross section can then be
written as
\begin{equation}
 \sigma_{T,L}=
 \frac{\epsilon^2Z^2\alpha^3}{4\pi^2}
 \sum_{s_+,s_-=\pm1}
 \int_{\rm phys}dx\,d^2\mathbf p_{+\perp}\,d^2\mathbf p_{-\perp}\,
 \frac{E\,T_{T,L}}
 {\kappa\,|p_{+z}p_{-z}|\,(\mathbf q^2+\mu^2)^2},
 \label{eq:exactxs}
\end{equation}
where
\begin{equation}
 p_{+z}=s_+\sqrt{x^2E^2-m_e^2-\mathbf p_{+\perp}^2},\qquad
 p_{-z}=s_-\sqrt{y^2E^2-m_e^2-\mathbf p_{-\perp}^2},\qquad s_\pm=\pm1.
\end{equation}
The sum in Eq.~\eqref{eq:exactxs} runs over the longitudinal-momentum branches. Here $s_\pm=+1$
corresponds to motion along the incident beam direction and $s_\pm=-1$ to the opposite direction.
At high energy the forward-forward branch $s_+=s_-=+1$ dominates, while branches containing a
backward lepton require a large longitudinal momentum transfer to the nucleus and are strongly
suppressed. The physical domain requires $m_e/E\le x\le1-m_e/E$ and that the quantities under
both square roots above be nonnegative.
With the beam direction chosen as the $z$ axis, we decompose the momentum transfer as
$\mathbf q=(\mathbf q_\perp,q_z)$, where $\mathbf q_\perp$ denotes the component transverse to
the incident beam. The longitudinal momentum transfer is retained exactly,
\begin{equation}
 q_z=\kappa-p_{+z}-p_{-z},\qquad
 \mathbf q^2=q_z^2+\mathbf q_\perp^2.
 \label{eq:qzexact}
\end{equation}
Thus Eq.~\eqref{eq:exactxs} contains no high-energy or collinear expansion; it is the exact finite-energy
result within the static-source, screened single-atom Born model. Appendix~\ref{app:norm} summarizes
its normalization and phase-space reduction.

\paragraph{High-energy variables and reduced kernel.}
The physical origin of the enhancement is most transparent in the high-energy regime. Using the energy
fractions $x$ and $y$ defined in Eq.~\eqref{eq:xydef}, it is convenient to introduce the total transverse
momentum of the pair as
\begin{equation}
 \mathbf Q_\perp\equiv
 \mathbf p_{+\perp}+\mathbf p_{-\perp}=-\mathbf q_\perp.
 \label{eq:Qdef}
\end{equation}
We then define the relative transverse momentum
\begin{equation}
 \mathbf r\equiv y\mathbf p_{+\perp}-x\mathbf p_{-\perp},
 \label{eq:rdef}
\end{equation}
so that
\begin{equation}
 \mathbf p_{+\perp}=\mathbf r+x\mathbf Q_\perp,\qquad
 \mathbf p_{-\perp}=-\mathbf r+y\mathbf Q_\perp.
 \label{eq:transversevars}
\end{equation}
The terms proportional to $x\mathbf Q_\perp$ and $y\mathbf Q_\perp$ describe the common transverse
motion of the pair, while $\pm\mathbf r$ describe its internal relative motion.

We now construct a high-energy reduction at finite $E$, assuming $E\gg M,m_e$ but not taking the
strict $E\to\infty$ limit. We retain the leading terms required for the finite-$E$ reduced cross section,
including the leading nonzero longitudinal momentum transfer. At leading power in this reduction, the two
electron-propagator denominators become
\begin{align}
 (p_--k)^2-m_e^2 &\simeq
 -\frac{(\mathbf r-y\mathbf Q_\perp)^2+a(x)}{y},\label{eq:propdenminus}\\
 (k-p_+)^2-m_e^2 &\simeq
 -\frac{(\mathbf r+x\mathbf Q_\perp)^2+a(x)}{x},
 \label{eq:propden}
\end{align}
where the common mass-squared scale is
\begin{equation}
 a\equiv a(x)=m_e^2-M^2x(1-x).
 \label{eq:ax}
\end{equation}
For a real photon, $M=0$ and $a=m_e^2$. For a timelike massive vector the second term lowers the
propagator scale. Its minimum occurs for symmetric energy sharing,
\begin{equation}
 \delta\mathrel{\equiv}a(1/2)=m_e^2-\frac{M^2}{4}\mathrel{>}0.
 \label{eq:amin}
\end{equation}
Thus the incident mass remains dynamically important even when $M/E\ll1$.

Writing
\begin{equation}
 d_+=(\mathbf r+x\mathbf Q_\perp)^2+a,\qquad
 d_-=(\mathbf r-y\mathbf Q_\perp)^2+a,
\end{equation}
it is useful to define
\begin{align}
 S(\mathbf r,\mathbf Q_\perp;x)&=
 \frac{1}{d_+}-\frac{1}{d_-},
 \label{eq:Sdef}\\
 \mathbf V(\mathbf r,\mathbf Q_\perp;x)&=
 \frac{\mathbf r+x\mathbf Q_\perp}{d_+}
 -\frac{\mathbf r-y\mathbf Q_\perp}{d_-}.
 \label{eq:Vdef}
\end{align}
At the same leading order, after expressing the transverse momenta in terms of $\mathbf r$ and
$\mathbf Q_\perp$, the exact tensor weights reduce to
\begin{equation}
 T_T\simeq 8E^2xy\,K_T,\qquad T_L\simeq 8E^2xy\,K_L.
 \label{eq:TtoK}
\end{equation}
The common factor $8E^2xy$ is the leading kinematic normalization. Factoring it out defines the
reduced kernels
\begin{equation}
 K_T=(x^2+y^2)|\mathbf V|^2+m_e^2S^2,\qquad
 K_L=4M^2x^2y^2S^2.
 \label{eq:KTKL}
\end{equation}
The first term in $K_T$ is the helicity-conserving structure, whereas the term proportional to
$m_e^2$ is helicity flipping. The longitudinal kernel is purely of the scalar $S^2$ type at this order.

The leading nonzero longitudinal transfer within the same finite-$E$ high-energy reduction is
\begin{equation}
 q_z\simeq\frac{\mathbf r^2+a(x)}{2Exy}+\frac{\mathbf Q_\perp^2}{2E}.
 \label{eq:qzHE}
\end{equation}
The corresponding finite-$E$ high-energy reduced cross section is
\begin{equation}
 \sigma_{T,L}^{\rm red}(E)=
 \frac{2\epsilon^2Z^2\alpha^3}{\pi^2}
 \int_{m_e/E}^{1-m_e/E}dx
 \int_{\mathbb R^2}d^2\mathbf r
 \int_{\mathbb R^2}d^2\mathbf Q_\perp\,
 \frac{K_{T,L}(x,\mathbf r,\mathbf Q_\perp)}
 {[\mathbf Q_\perp^2+q_z^2+\mu^2]^2}.
 \label{eq:reducedfinite}
\end{equation}
Equations~\eqref{eq:propdenminus}--\eqref{eq:reducedfinite} define the finite-$E$ high-energy reduction of the exact
result in Eq.~\eqref{eq:exactxs}, with the transverse integration domains extended to the full planes
while retaining the physical energy-fraction endpoints and the leading nonzero $q_z$. Its accuracy for
the integrated cross section is tested directly against the exact finite-energy Dirac calculation below;
it should not yet be confused with the strict $E\to\infty$ limit.

Only after subsequently taking the strict $E\to\infty$ limit at fixed $x$, $\mathbf r$, and
$\mathbf Q_\perp$ does Eq.~\eqref{eq:qzHE} give $q_z\sim1/E\to0$; this is a consequence of the
limit rather than an additional assumption. The energy-fraction interval simultaneously approaches
$(0,1)$. The resulting strict high-energy Born expression is
\begin{equation}
 \sigma_{T,L}^{\infty}=
 \frac{2\epsilon^2Z^2\alpha^3}{\pi^2}
 \int_0^1dx
 \int_{\mathbb R^2}d^2\mathbf r
 \int_{\mathbb R^2}d^2\mathbf Q_\perp\,
 \frac{K_{T,L}(x,\mathbf r,\mathbf Q_\perp)}
 {(\mathbf Q_\perp^2+\mu^2)^2}.
 \label{eq:reducedxs}
\end{equation}
Thus the three levels used below are distinct: Eq.~\eqref{eq:exactxs} is exact at finite energy
within the static-source screened Born model; Eq.~\eqref{eq:reducedfinite} is its finite-energy
high-energy reduction with the transverse domains already extended to the full planes; and
Eq.~\eqref{eq:reducedxs} is the subsequent strict $E\to\infty$ limit.
The ratio to ordinary-photon pair production is especially useful. To keep the material and the
level of approximation explicit, we define
\begin{equation}
 R_{T,X}^{\cal M}(E,M)\equiv
 \frac{\sigma_{T,X}^{\cal M}(E,M)}
 {\epsilon^2\sigma_{\gamma,X}^{\cal M}(E)},
 \qquad X\in\{{\rm exact},{\rm red},\infty\}.
 \label{eq:RT}
\end{equation}
Here ${\cal M}$ labels the material, while $X={\rm exact}$, ${\rm red}$, and $\infty$ denote the
exact finite-energy result, the finite-$E$ high-energy reduction, and the strict high-energy limit,
respectively. For $X=\infty$, the energy argument is understood to be removed after taking
$E\to\infty$, and we write $R_{T,\infty}^{\cal M}(M)$. The massive-vector and real-photon cross
sections in each ratio are evaluated at the same level of approximation. Overall coupling and much of
the target normalization cancel, exposing the mass-dependent conversion effect. By construction each
of these single-atom ratios approaches unity as $M\to0$. The medium-modified notation
$R_{T,{\rm med}}^{\cal M}(E,M)$ is introduced separately in Sec.~\ref{sec:snd}.

The scale in Eq.~\eqref{eq:ax} is also the timelike counterpart of the standard spacelike
virtual-photon pair-production scale $m_e^2+Q_{\rm virt}^2x(1-x)$
\cite{IvanovMelnikov}. Here $Q_{\rm virt}^2$ denotes spacelike virtuality, not the transverse
transfer $\mathbf Q_\perp^2$ or the screening scale $\mu^2$. After the continuation
$Q_{\rm virt}^2\to-M^2$, the one-photon transverse impact factor in that work reduces algebraically
to the same scalar and vector structures as our high-energy Born kernel, up to trivial sign and
energy-fraction conventions.

\subsection{Numerical results and independent checks}
To validate the reduced high-energy kernels in Eq.~\eqref{eq:KTKL}, we compare the corresponding
finite-$E$ reduced calculation with an independent exact finite-energy calculation based on
Eq.~\eqref{eq:exactxs} and the full Dirac current. We use a lead benchmark, $Z=82$, for which the
screening prescription in Eq.~\eqref{eq:screen} gives $\mu_{\rm Pb}\simeq0.020$ MeV. At $M=1$ MeV,
the exact and finite-$E$ reduced calculations at $E=400$ MeV, together with the strict $E\to\infty$
result for the same screened lead benchmark, are
\begin{equation}
 \begin{aligned}
  \text{exact finite-}E: \qquad
  &R_{T,{\rm exact}}^{\rm Pb}=27.481,
  &\qquad \frac{\sigma_L}{\sigma_T}&=0.809582,\\
  \text{finite-}E\text{ reduced}: \qquad
  &R_{T,{\rm red}}^{\rm Pb}=27.4996,
  &\qquad \frac{\sigma_L}{\sigma_T}&=0.809619,\\
  \text{strict }E\to\infty: \qquad
  &R_{T,\infty}^{\rm Pb}=25.5088,
  &\qquad \frac{\sigma_L}{\sigma_T}&=0.80718.
 \end{aligned}
 \label{eq:benchmark}
\end{equation}
The first two results agree at better than the $10^{-3}$ relative level, validating the reduced
high-energy kernels against the full Dirac calculation. The difference between the finite-$E$ reduced
and strict $E\to\infty$ results quantifies residual finite-energy effects rather than an error of the
kernel reduction. The sizable value of $\sigma_L/\sigma_T$ characterizes the relative response to an
incident physical helicity-zero state and should not be interpreted as a source polarization fraction.

To test the finite-$E$ reduction at the lower energies relevant to the LSND
application in Sec.~\ref{sec:lsnd}, we repeat the comparison for carbon. We consider
$E=18$, $30$, and $50$ MeV and $M=0$, $0.8$, $0.95$, $1.00$, and $1.01$ MeV,
using the same screened potential in the exact and reduced calculations. On this
grid, the absolute transverse cross sections agree within $0.65\%$, while their
photon-normalized enhancements agree within $0.30\%$. An independent
phase-space integration using explicit external-spinor amplitudes reproduces the
exact rates within $0.013\%$. These checks assess numerical consistency and the
accuracy of the finite-$E$ reduction within the specified Born model. The LSND
results presented in Sec.~\ref{sec:lsnd} use the exact finite-energy calculation.

\begin{figure}[H]
 \centering
 \includegraphics[width=.72\textwidth]{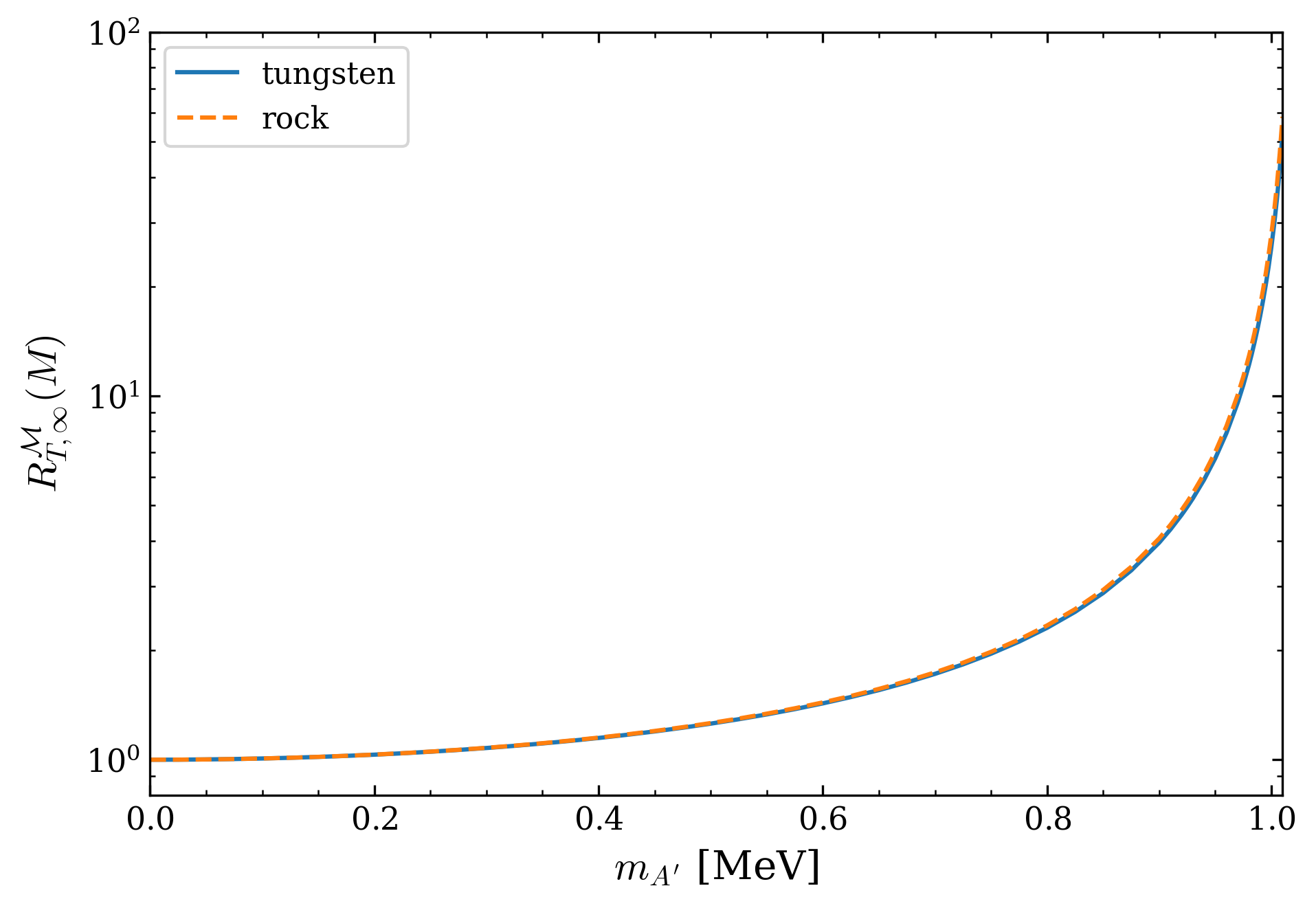}
 \caption{High-energy-limit ($E\to\infty$) transverse enhancement
 $R_{T,\infty}^{\cal M}(M)$ as a function of the dark-photon mass in the screened single-atom Born
 model. The rock curve combines the Ca, C, O, and Si components used in the SND@LHC propagation
 model.}
 \label{fig:rt}
\end{figure}

Figure~\ref{fig:rt} shows the transverse enhancement in the high-energy limit, $E\to\infty$, as a
function of the dark-photon mass $M$, for tungsten and for the effective rock composition used later
for SND@LHC. The enhancement grows rapidly as $M$ approaches the $e^+e^-$ threshold. At
$M=1.00$ and $1.01$ MeV, the tungsten curve gives
\begin{equation}
 R_{T,\infty}^{W}(1.00~{\rm MeV})=25.65,\qquad
 R_{T,\infty}^{W}(1.01~{\rm MeV})=52.68,
\end{equation}
while the corresponding rock curve gives
\begin{equation}
 R_{T,\infty}^{\rm rock}(1.00~{\rm MeV})=27.78,\qquad
 R_{T,\infty}^{\rm rock}(1.01~{\rm MeV})=58.61.
\end{equation}

\subsection{Origin of the threshold enhancement}
\label{sec:threshold}
The numerical results above show a rapid increase of $R_{T,\infty}$ as $M$ approaches the $e^+e^-$ threshold.
Its interpretation requires distinguishing the pre-asymptotic region sampled by our benchmarks from
the ultimate screened threshold limit. With $\delta$ defined in
Eq.~\eqref{eq:amin}, the propagator scale can be written exactly as
\begin{equation}
 a(x)=\delta+M^2\left(x-\frac12\right)^2.
 \label{eq:adelta}
\end{equation}
In the strict $E\to\infty$ Born limit, the helicity-flip term $m_e^2S^2$ in Eq.~\eqref{eq:KTKL} is responsible for the divergence of the integrated transverse cross section at the screened threshold. The helicity-conserving contribution has only a logarithmic singularity in this limit and remains integrable over the energy fraction. For the helicity-flip contribution, the relative transverse momentum can be integrated analytically. For $Q\equiv|\mathbf Q_\perp|=|\mathbf q_\perp|$ one obtains
\begin{equation}
 I_S(Q,a)\equiv\int d^2\mathbf r\,S^2
 =\frac{2\pi}{a}\left[1-F\!\left(\frac{Q^2}{a}\right)\right],
 \label{eq:IS}
\end{equation}
where
\begin{equation}
 F(t)=\frac{4\,{\rm asinh}(\sqrt t/2)}{\sqrt{t(4+t)}}.
\end{equation}
A short derivation of Eq.~\eqref{eq:IS}, obtained by combining the two denominators with a Feynman
parameter and carrying out the two-dimensional $\mathbf r$ integral, is given in
Appendix~\ref{app:is}.

Equation~\eqref{eq:IS} also clarifies which momentum region is responsible for the threshold
singularity. For $Q^2\ll a$,
\begin{equation}
 I_S(Q,a)=\frac{\pi Q^2}{3a^2}
 +{\cal O}\!\left(\frac{Q^4}{a^3}\right).
 \label{eq:smallQ}
\end{equation}
The explicit factor $Q^2$ reflects the cancellation of the two Bethe--Heitler contributions at zero
transverse momentum transfer: for fixed $a>0$, $I_S\to0$ as $Q\to0$.
The applicability of the small-$Q$ expansion in Eq.~\eqref{eq:smallQ}
to the momentum-transfer integral depends on the relative size of $a$ and
the screening scale $\mu^2$.

\paragraph{a) Pre-asymptotic region, $\mu^2\ll\delta\ll m_e^2$.}
Define the transfer-integrated helicity-flip kernel
\begin{equation}
 J_S(a,\mu)\equiv\int\frac{d^2\mathbf Q_\perp}{(Q^2+\mu^2)^2}\,I_S(Q,a).
 \label{eq:JSdef}
\end{equation}
For $a\gg\mu^2$, the range $\mu^2\ll Q^2\ll a$ gives a logarithm. Integrating the
\emph{exact} expression in Eq.~\eqref{eq:IS} before expanding gives
\begin{equation}
 J_S(a,\mu)=\frac{\pi^2}{3a^2}
 \left[\ln\frac{a}{\mu^2}+\frac23
 +{\cal O}\!\left(\frac{\mu^2}{a}\ln\frac{a}{\mu^2}\right)\right].
 \label{eq:JSpre}
\end{equation}
The exact one-parameter representation and the expansion are derived in Appendix~\ref{app:is}.
The transfer integral is logarithmically spread between the screening scale and $Q^2\sim a$;
it is not concentrated only at $Q\sim\mu$. Substituting Eq.~\eqref{eq:adelta} and integrating
near $x=1/2$ therefore gives the helicity-flip contribution
\begin{equation}
 \sigma_T^{\rm flip}\propto\frac{m_e^2}{M\delta^{3/2}}
 \left[\ln\frac{\delta}{\mu^2}+{\cal O}(1)\right],
 \qquad \mu^2\ll\delta\ll m_e^2.
 \label{eq:thresholdpre}
\end{equation}
This is not a pure $\delta^{-3/2}$ law: the logarithm, finite ratios of scales, and the
helicity-conserving contribution change the effective slope of the full $R_{T,\infty}$.

\paragraph{b) Ultimate screened limit, $\delta\ll\mu^2$.}
The strict threshold limit is controlled by the opposite ordering. Atomic screening supplies a
momentum scale $Q\sim\mu$ that remains finite as $\delta\to0$. Hence, in the region that controls the
screened transfer integral, $a\to0$ implies $Q^2/a\to\infty$, and
\begin{equation}
 I_S(Q,a)\longrightarrow\frac{2\pi}{a}.
 \label{eq:largeQ}
\end{equation}
The singular part of the transverse cross section therefore factorizes schematically as
\begin{equation}
 \sigma_T^{\rm sing}\propto
 m_e^2\int_0^1\frac{dx}{a(x)}
 \int\frac{d^2\mathbf Q_\perp}{(Q^2+\mu^2)^2}.
 \label{eq:singfactor}
\end{equation}
The screened transfer integral is finite,
\begin{equation}
 \int\frac{d^2\mathbf Q_\perp}{(Q^2+\mu^2)^2}
 =\frac{\pi}{\mu^2},
\end{equation}
so it changes the coefficient but introduces no additional threshold singularity. The remaining
energy-fraction integral is
\begin{align}
 \int_0^1\frac{dx}{a(x)}
 &=
 \frac{2}{M\sqrt{\delta}}
 \arctan\!\left(\frac{M}{2\sqrt{\delta}}\right)
 \nonumber\\
 &\longrightarrow \frac{\pi}{M\sqrt{\delta}},
 \qquad \delta\to0^+ .
 \label{eq:xthreshold}
\end{align}
Consequently the strict screened single-atom Born asymptote is
\begin{equation}
 R_{T,\infty}\propto\delta^{-1/2},
 \qquad \delta\ll\mu^2,\quad M\to2m_e^- .
 \label{eq:threshold}
\end{equation}
Thus the $Q\to0$ limit is nonsingular because of the Bethe--Heitler cancellation, whereas the
ultimate near-threshold singularity arises from $a(x)\to0$ at finite screened momentum transfer.
The small-$Q$ expansion in Eq.~\eqref{eq:smallQ}, valid for $Q^2\ll a$, cannot be applied
in the ultimate screened regime $a\ll\mu^2$, where the relevant momentum transfers satisfy
$Q^2\sim\mu^2\gg a$.

\paragraph{c) Location of the numerical benchmarks.}
For tungsten, $\mu_W\simeq0.01933$ MeV and $\mu_W^2\simeq3.74\times10^{-4}$ MeV$^2$.
At $M=1.00$ and $1.01$ MeV, respectively,
\begin{equation}
 \frac{\delta}{\mu_W^2}\simeq29.8\quad\hbox{and}\quad16.3.
 \label{eq:thresholdscales}
\end{equation}
These points lie on the pre-asymptotic side of the crossover, not in the domain of
Eq.~\eqref{eq:threshold}. The quoted benchmarks give
$R_{T,\infty}^{W}(1.01~{\rm MeV})/R_{T,\infty}^{W}(1.00~{\rm MeV})\simeq2.054$,
corresponding to an effective scaling
$R_{T,\infty}^{W}\propto\delta^{-1.20}$ between these two points.
Independent integration of the helicity-flip term alone gives a ratio
of about 2.137, implying an effective scaling
$\sigma_T^{\rm flip}\propto\delta^{-1.26}$ over the same interval.
This is consistent with the logarithmic softening of the
$\delta^{-3/2}$ rise in Eq.~\eqref{eq:thresholdpre}.
The scale $\delta=\mu_W^2$ occurs at $M\simeq1.02127$ MeV, about $0.73$ keV below $2m_e$;
the strict $\delta\ll\mu_W^2$ limit lies parametrically closer still. Our numerical upper mass
$1.01$ MeV is about $12$ keV below threshold, so the ultimate asymptote is not a description of
the displayed endpoint values.

\paragraph{d) Formation length and medium coherence.}
The formal divergence in Eq.~\eqref{eq:threshold} is specific to the screened single-atom Born
model and does not imply an infinite conversion probability in a macroscopic detector. Just below the vacuum
threshold for $A'\to e^+e^-$, the same small denominator that enhances the Born cross section
also increases the formation length $\ell_f$ over which the pair-conversion amplitude builds up
coherently in the nuclear Coulomb field. Amplitudes formed a longitudinal distance $\Delta z$
apart lose coherence when their relative phase $\Delta\varphi\simeq q_z\Delta z$ becomes of
order unity. To leading high-energy order,
\begin{equation}
 \ell_f\simeq\frac{1}{q_z}
 \simeq\frac{2Exy}{\mathbf r^2+a(x)+xyQ^2}.
 \label{eq:formation}
\end{equation}
For a static source, the pair carries energy $E$ and has invariant mass
at least $2m_e$. When the leptons share the energy equally and both move along the
incident direction, the pair carries the largest possible longitudinal momentum.
The minimum longitudinal momentum transfer to the nucleus is then
\begin{equation}
 q_{\rm min}=\sqrt{E^2-M^2}-\sqrt{E^2-4m_e^2}
 \simeq\frac{4m_e^2-M^2}{2E}.
 \label{eq:qmin}
\end{equation}
The high-energy expression follows from Eq.~\eqref{eq:qzHE} at
$x=1/2$ and $\mathbf r=\mathbf Q_\perp=0$. At fixed $E$, the maximum formation length
$\ell_f^{\rm max}\simeq 1/q_{\rm min}$ thus exceeds the real-photon value by a factor
$m_e^2/\delta=[1-M^2/(4m_e^2)]^{-1}$ to leading order.
This enhancement persists even for $M/E\ll1$.

When $\ell_f$ becomes sufficiently long, the forming pair can undergo multiple Coulomb scattering
from several atoms before the conversion process is complete. Interference among amplitudes associated
with these scattering centers produces the LPM suppression
\cite{LandauPomeranchuk,Migdal,KleinLPM}. Thus the same near-threshold kinematics that enhances the single-atom Born
cross section also makes medium coherence increasingly important. This effect is negligible for the
LSND application considered below, where the much lower incident energies make the single-atom
description correspondingly more reliable, but it becomes important at SND@LHC energies and is
included explicitly in Sec.~\ref{sec:snd}. Higher-order Coulomb interactions between the produced
leptons and the nucleus, mutual Coulomb attraction between the final-state electron and positron,
and refinements of the atomic form factor are not included in the screened-Born calculation and
introduce additional near-threshold systematics. Because such omitted effects become increasingly
important very
close to the $e^+e^-$ threshold, we conservatively restrict the numerical study to $M\le1.01$ MeV.
This mass limit is a scope choice rather than a rigorous boundary below which all omitted corrections
are guaranteed to be negligible.

\section{Phenomenological implications}
\label{sec:applications}

Both applications below involve dark photons produced through $\pi^0\to\gamma A'$.
Angular-momentum conservation forbids a helicity-zero $A'$ in the pion rest frame. A noncollinear
laboratory boost can generate a longitudinal component relative to the new momentum direction,
with a fraction $f_L$ that depends on the pion boost and decay angle.
In the limit of an ultrarelativistic pion, averaging over isotropic decays in the pion
rest frame without acceptance cuts gives $\langle f_L\rangle\mathrel{\simeq}8.6\times10^{-4}$
at $M=1$ MeV. At fixed incident energy, the fractional change in the interaction
rate relative to a purely transverse flux is $f_L(\sigma_L/\sigma_T-1)$ for each channel.
For LSND, the proxy energy spectrum does not retain the parent-pion kinematics
needed to determine $f_L$ in the comparison window. We therefore assume a purely
transverse flux for both detection channels. For SND@LHC, we
explicitly check the effect of the acceptance-weighted longitudinal component in
Sec.~\ref{sec:snd}.

\subsection{Implications for the LSND constraint}
\label{sec:lsnd}
A phenomenological reinterpretation of LSND data has been used to constrain sub-MeV dark photons
produced through $\pi^0\to\gamma A'$ \cite{PospelovTsai}. This recast is the source of the
sub-MeV LSND contour used in the constraint comparison below. Section~V of
Ref.~\cite{PospelovTsai} considers the loop-induced decay $A'\to3\gamma$ and Compton-like
absorption $A'e^-\to\gamma e^-$, and applies these channels to beam-dump
constraints, including LSND production through $\pi^0\to\gamma A'$. Nuclear-field conversion
$A'Z\to e^+e^-Z$ is not included in that detector-channel treatment. We quantify this additional channel by comparing it
with the Compton-scattering contribution, rather than reproducing the complete published recast.
The LSND detector consisted primarily of mineral
oil; for the interaction-rate comparison we approximate its composition as CH$_2$. Denoting the
electron and carbon number densities by $n_e$ and $n_C$, respectively, this gives $n_e\simeq8n_C$.

For dark Compton (DC) scattering, let $p$ and $p'$ denote the initial and final electron
four-momenta, $k$ the incident dark-photon four-momentum, and $k_\gamma$ the outgoing
real-photon four-momentum, with $\varepsilon_{A'}$ and $\varepsilon_\gamma$ the corresponding
polarization vectors. We evaluate this channel using
the exact tree-level massive-vector amplitude
\begin{align}
 \mathcal{A}_{\rm DC}=\epsilon e^2\bar u(p')\Bigg[
 &\slashed{\varepsilon}^{\,*}_\gamma
 \frac{\slashed p+\slashed k+m_e}{(p+k)^2-m_e^2}\slashed{\varepsilon}_{A'}
 +\slashed{\varepsilon}_{A'}
 \frac{\slashed p-\slashed{k}_\gamma+m_e}{(p-k_\gamma)^2-m_e^2}
 \slashed{\varepsilon}^{\,*}_\gamma
 \Bigg]u(p).
 \label{eq:comptonM}
\end{align}
We integrate the exact two-body phase space in the electron rest frame. For the LSND rate, we average over the two transverse polarizations of the incident dark photon. For the inverse process $\gamma e^-\to A'e^-$, the squared matrix element, averaged over the initial electron spin and photon polarizations and summed over the final electron spin and all three dark-photon polarizations, agrees with Appendix~A of Ref.~\cite{InanKisselev}. The transverse dark-Compton cross section reduces to $\epsilon^2$ times the Klein--Nishina result for $M\to0$. The published LSND $\nu_e e^-$ elastic-scattering analysis selected electron energies in the range $18<E_e<50$ MeV, with the lower cut suppressing backgrounds from $^{12}\mathrm B$ beta decay and 15.1 MeV nuclear gamma rays \cite{LSNDElastic}. Motivated by this selection, we use $18<E_{\rm vis}<50$ MeV as a common visible-energy window for both channels. Under ideal full containment, this window corresponds to $18<E_{A'}<50$ MeV, where $E_{A'}\equiv E$ is the incident dark-photon energy. At $M=1$ MeV, the finite-mass transverse dark-Compton cross section over this energy interval differs from the simple $\epsilon^2$-rescaled Klein--Nishina result by only about 1--3\%. Thus dark Compton scattering remains close to ordinary-photon rescaling, in marked contrast with the strong mass-induced enhancement of nuclear-field pair conversion.

For the pair channel we evaluate the exact finite-energy cross section of Eq.~\eqref{eq:exactxs}
with the carbon screening scale. No high-energy reduction is used for the LSND
conversion rate. We obtain the dimensionless factor $R_{T,{\rm exact}}^C(E,M)$
by dividing the exact transverse dark-photon cross section by $\epsilon^2$
times the corresponding screened-Born real-photon cross
section. Both cross sections are evaluated at the same incident energy with the same screened
carbon potential. For the absolute photon normalization we use the nuclear-field pair-production
cross section tabulated in the National Institute of Standards and Technology (NIST) XCOM database
\cite{XCOM}. XCOM provides reference photon interaction cross sections over a broad range of
photon energies and target materials. Thus the pair-conversion input used in the LSND folding
is
\begin{equation}
 \sigma_{A'C}^{\rm pair}(E,M)
 =\epsilon^2 R_{T,{\rm exact}}^C(E,M)\,\sigma_{\gamma C}^{\rm XCOM}(E).
 \label{eq:LSNDpairxs}
\end{equation}
In the relevant interval the XCOM per-atom cross section is approximately $0.111$ barn at 18 MeV,
$0.142$ barn at 30 MeV, and $0.171$ barn at 50 MeV. At LSND energies, the ordinary-photon nuclear
pair-production cross section has not yet reached its asymptotic high-energy value. We therefore
use the energy-dependent XCOM cross section for the absolute photon normalization, while obtaining
the mass-dependent enhancement factor from the exact finite-energy calculation.
At each mass, this normalization is evaluated directly with the corresponding
real-photon result, without fixing the folded ratio at a reference mass.

A comparison of the two dark-photon channels also requires the incident energy distribution. We reconstruct the incident dark-photon spectrum at the LSND detector using the decay-product spectrum obtained from the published LSND beam Monte Carlo for hypothetical $\pi^0\to\nu_\mu\bar\nu_\mu$ decays \cite{LSNDPi0}. That spectrum is the neutrino energy distribution at the detector center and therefore incorporates the simulated pion production and source-to-detector geometry. Both $\pi^0\to\nu_\mu\bar\nu_\mu$ and $\pi^0\to\gamma A'$ are two-body decays of a spin-zero pion and hence isotropic in the pion rest frame. For $M\ll m_{\pi^0}$, the dark-photon energy and momentum magnitude in that frame differ from the corresponding neutrino quantities by relative amounts of ${\cal O}(M^2/m_{\pi^0}^2)$, about $5.5\times10^{-5}$ at $M=1$ MeV. We therefore use the published LSND decay-product spectrum as a proxy for the incident $A'$ spectrum. The LSND study reports a mean energy of 229.8 MeV and a root-mean-square spread of 129.0 MeV for the simulated neutrinos from $\pi^0\to\nu_\mu\bar\nu_\mu$ at the detector center. Because a numerical table of the spectrum is not available, we digitize its reported shape and apply an affine calibration so that the reconstructed distribution reproduces these two published moments. Neither the small rest-frame kinematic differences nor the agreement with these moments establishes the accuracy of the reconstructed low-energy tail in the comparison window. We denote the resulting normalized distribution by $f(E)$, with $\int dE\,f(E)=1$.

For nuclear-field $e^+e^-$ pair conversion, we assume ideal full containment and
neglect the nuclear recoil energy, so that $E_{\rm vis}\simeq E_++E_-\simeq E_{A'}$.
The visible-energy selection then restricts the incident dark-photon energy
to $18<E_{A'}<50$ MeV. At $M=1$ MeV, the exact finite-energy calculation gives median laboratory opening angles
of about 20 mrad at $E_{A'}=30$ MeV and 12 mrad at 50 MeV, with an interaction-rate-weighted median of about
15 mrad ($0.86^\circ$) for the comparison window. The LSND detector had no
tracking system and identified electron-like events through the Cherenkov and scintillation light
recorded by its photomultiplier tubes \cite{LSNDDetector}. The highly collimated $e^+e^-$ pair
could therefore produce overlapping optical signals resembling a single electron-like event.
Determining its reconstruction and particle-identification (PID) efficiencies
relative to those of dark Compton scattering requires a detector-specific
simulation.

For dark Compton scattering, the final state is an electron plus a photon. As a reference
calorimetric treatment we assume ideal full containment, for which
$E_{\rm vis}\simeq E_\gamma+T_e\simeq E_{A'}$, where $E_\gamma$ is the outgoing-photon energy and $T_e$ is the recoil-electron kinetic energy.
The same $18$--$50$ MeV visible-energy window then corresponds to $18<E_{A'}<50$ MeV. This
full-containment assumption allows us to apply the same visible-energy selection
to both channels. We discuss the effects of incomplete containment and
event reconstruction below.

In this comparison window, the exact minimum longitudinal momentum transfer
$q_{\rm min}$ in Eq.~\eqref{eq:qmin} decreases with increasing $E$ and $M$.
Its value at $E=50$ MeV and $M=1.01$ MeV bounds the formation length by
$\ell_f<0.81$ nm for $M\le1.01$ MeV.
For mineral oil we adopt a mass density of $0.85~{\rm g\,cm}^{-3}$ and a radiation length
$X_0=52.7$ cm. The accumulated-scattering diagnostic then satisfies
$E_s^2\ell_f/[X_0a(x)]<1.2\times10^{-4}$, where
$E_s=m_e\sqrt{4\pi/\alpha}$ \cite{LSNDDetector,KleinLPM}.
This supports neglecting LPM suppression in the LSND comparison.
The diagnostic compares scattering and propagator scales and is not a bound
on the full cross-section uncertainty.

\begin{figure}[t]
 \centering
 \includegraphics[width=.64\textwidth]{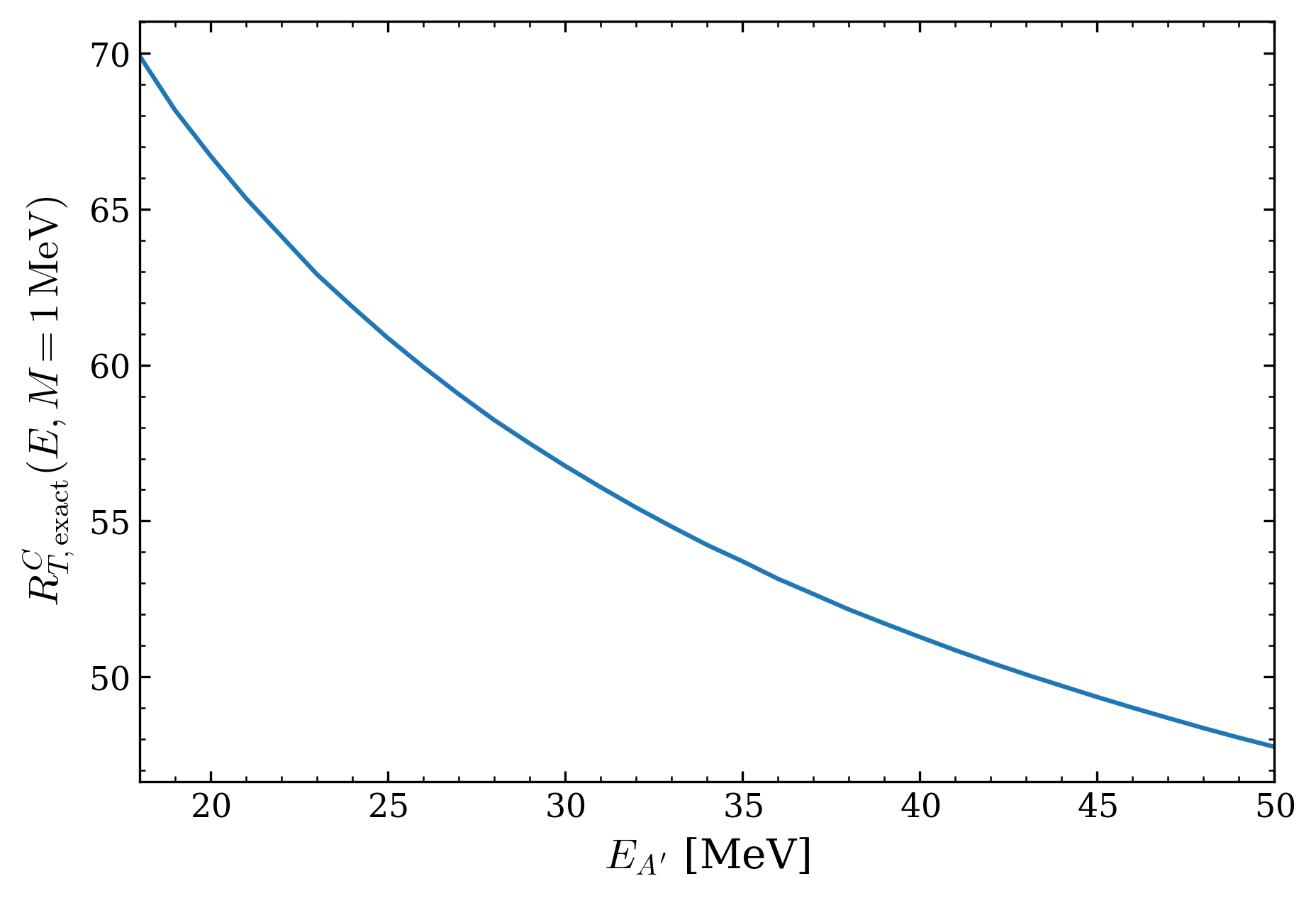}
 \caption{Finite-energy transverse enhancement $R_{T,{\rm exact}}^C(E,M)$ for carbon at $M=1$ MeV over the
 18--50 MeV LSND visible-energy window. The enhancement is relative to $\epsilon^2$ times the
 screened-Born real-photon cross section at the same energy.}
 \label{fig:lsndrt}
\end{figure}

Figure~\ref{fig:lsndrt} shows the finite-energy nuclear-field pair-conversion enhancement factor
$R_{T,{\rm exact}}^C(E,M)$ for carbon at $M=1$ MeV over the LSND energy window.
It decreases from about 70 at 18 MeV to about 48 at 50 MeV. The decrease with energy reflects
diminishing finite-energy effects, including the longitudinal
momentum transfer $q_z$, which is smaller for the dark photon than for a real photon at the same
energy. As $E\to\infty$, this difference vanishes, but the mass-dependent propagator scale
$a(x)=m_e^2-M^2x(1-x)$ remains, preserving a substantial pair-conversion enhancement.

\begin{figure}[t]
 \centering
 \includegraphics[width=.72\textwidth]{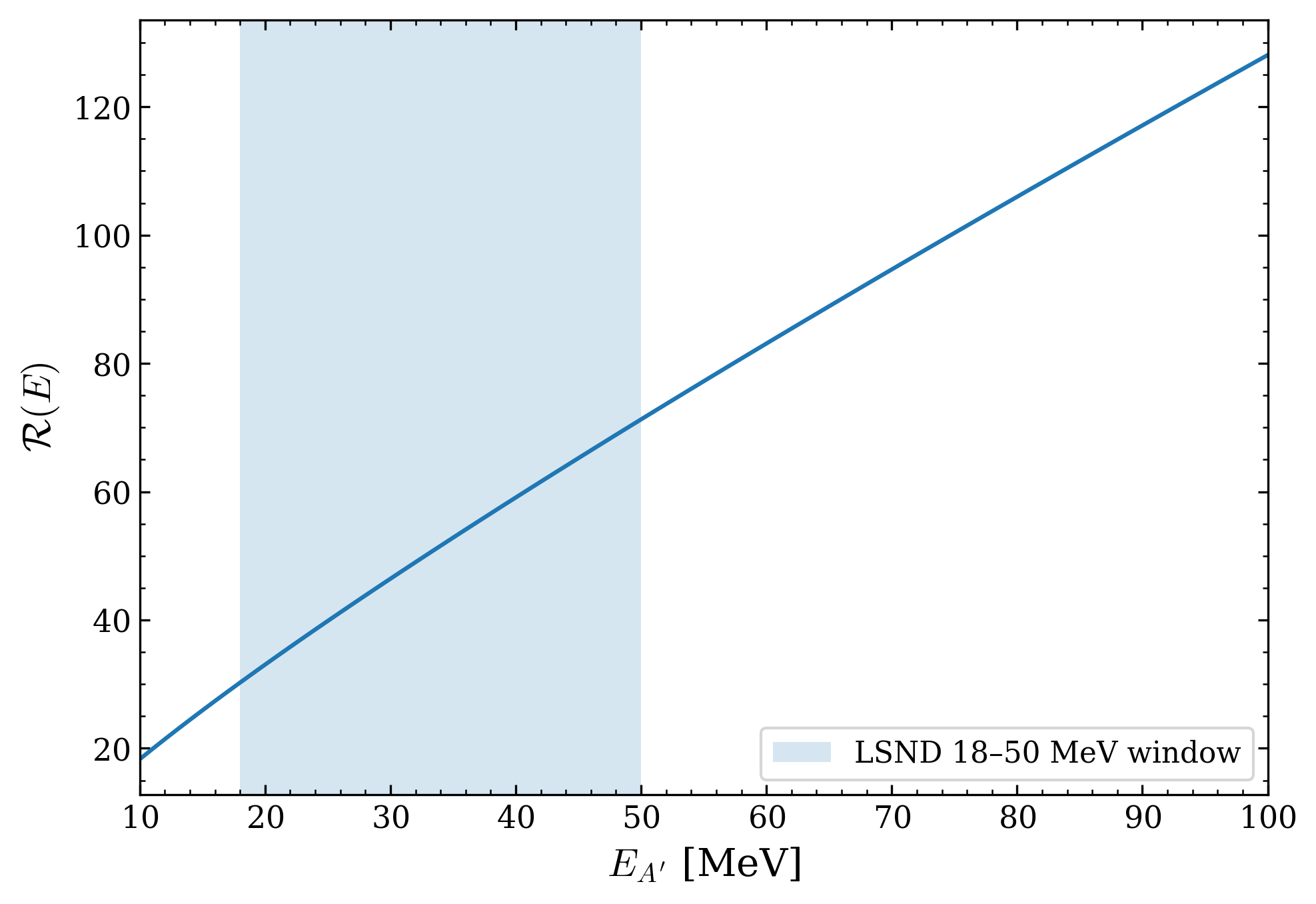}
 \caption{Energy-dependent interaction-rate ratio ${\cal R}(E)$ at $M=1$ MeV. The numerator is the
 exact finite-energy screened-Born pair-conversion cross section on carbon, while the denominator
 contains the exact total transverse dark-Compton cross section multiplied by $n_e/n_C\simeq8$.
 The shaded band marks the 18--50 MeV LSND visible-energy window. No incident-spectrum weighting is
 used in this figure.}
 \label{fig:lsndratio}
\end{figure}

At fixed incident energy the common source spectrum cancels from the ratio of the two interaction
rates. To display this comparison independently of the LSND spectrum, define in the screened Born
model
\begin{equation}
 {\cal R}(E)\equiv
 \frac{\sigma_T^{C,{\rm Born}}(A'C\to e^+e^-C)}
 {8\,\sigma_T^{\rm tot}(A'e\to\gamma e)}.
 \label{eq:Rlocal}
\end{equation}
The factor of eight accounts for $n_e/n_C\simeq8$ in CH$_2$. Figure~\ref{fig:lsndratio} shows the
energy-dependent exact finite-energy result. In the LSND window ${\cal R}(E)$ rises from about 30 at
18 MeV to 46 at 30 MeV and 71 at 50 MeV. The figure is independent of the incident $A'$ spectrum.
Replacing the screened-Born pair-conversion cross section in Eq.~\eqref{eq:Rlocal} with the
XCOM-normalized expression of Eq.~\eqref{eq:LSNDpairxs} changes the pair-to-Compton ratio
by only about one percent over this energy interval.

It is useful to separate the ordinary competition of the two electromagnetic channels from the
finite-mass enhancement. For an ordinary photon in CH$_2$, the XCOM nuclear pair-production rate on
carbon divided by the Compton rate on the eight atomic electrons is approximately 0.42, 0.81, and
1.47 at 18, 30, and 50 MeV, respectively. Thus ordinary-photon Compton scattering and nuclear-field
pair production are already comparable at the interaction-rate level in this energy range.
This is not solely a threshold issue: even in the photon-rescaling limit $M\to0$, nuclear-field pair
conversion is an order-one additional electromagnetic interaction in the same energy window.
Its contribution to the \emph{selected} LSND sample still depends on containment and relative
reconstruction efficiencies. For a $1$ MeV dark photon, the Compton channel remains close to a
simple $\epsilon^2$ rescaling, whereas
the pair channel receives $R_{T,{\rm exact}}^C\simeq48$--70. This selectively amplifies pair conversion, raising
the energy-dependent pair-to-Compton ratio to the tens and giving the spectrum-folded
full-containment value near 59.

For the spectrum-folded comparison we use the XCOM-normalized pair cross section and the exact total
transverse dark-Compton cross section in the same full-containment window,
\begin{align}
 I_{\rm pair}^{\rm full}&=\int_{18}^{50}dE\,f(E)R_{T,{\rm exact}}^C(E,M)\sigma_{\gamma C}^{\rm
XCOM}(E),\label{eq:LSNDpairfold}\\
 I_{\rm DC}^{\rm full}&=\int_{18}^{50}dE\,f(E)\,
 \sigma_T^{\rm tot}(A'e\to\gamma e)/\epsilon^2 .
 \label{eq:LSNDfold}
\end{align}
At $M=1$ MeV, using the same 1~MeV spectrum binning as in the reconstructed LSND proxy,
\begin{equation}
 I_{\rm pair}^{\rm full}\simeq0.253~{\rm barn},\qquad
 I_{\rm DC}^{\rm full}\simeq5.36\times10^{-4}~{\rm barn}.
\end{equation}
Including $n_e/n_C\simeq8$ gives
\begin{equation}
 {\cal R}_{\rm LSND}^{\rm folded,full}
 =\frac{I_{\rm pair}^{\rm full}}{8I_{\rm DC}^{\rm full}}\simeq59.
 \label{eq:LSNDratio}
\end{equation}
The sensitivity of this result to the reconstructed LSND spectrum is examined in
Appendix~\ref{app:lsndrobust}.

\begin{figure}[t]
 \centering
 \includegraphics[width=.72\textwidth]{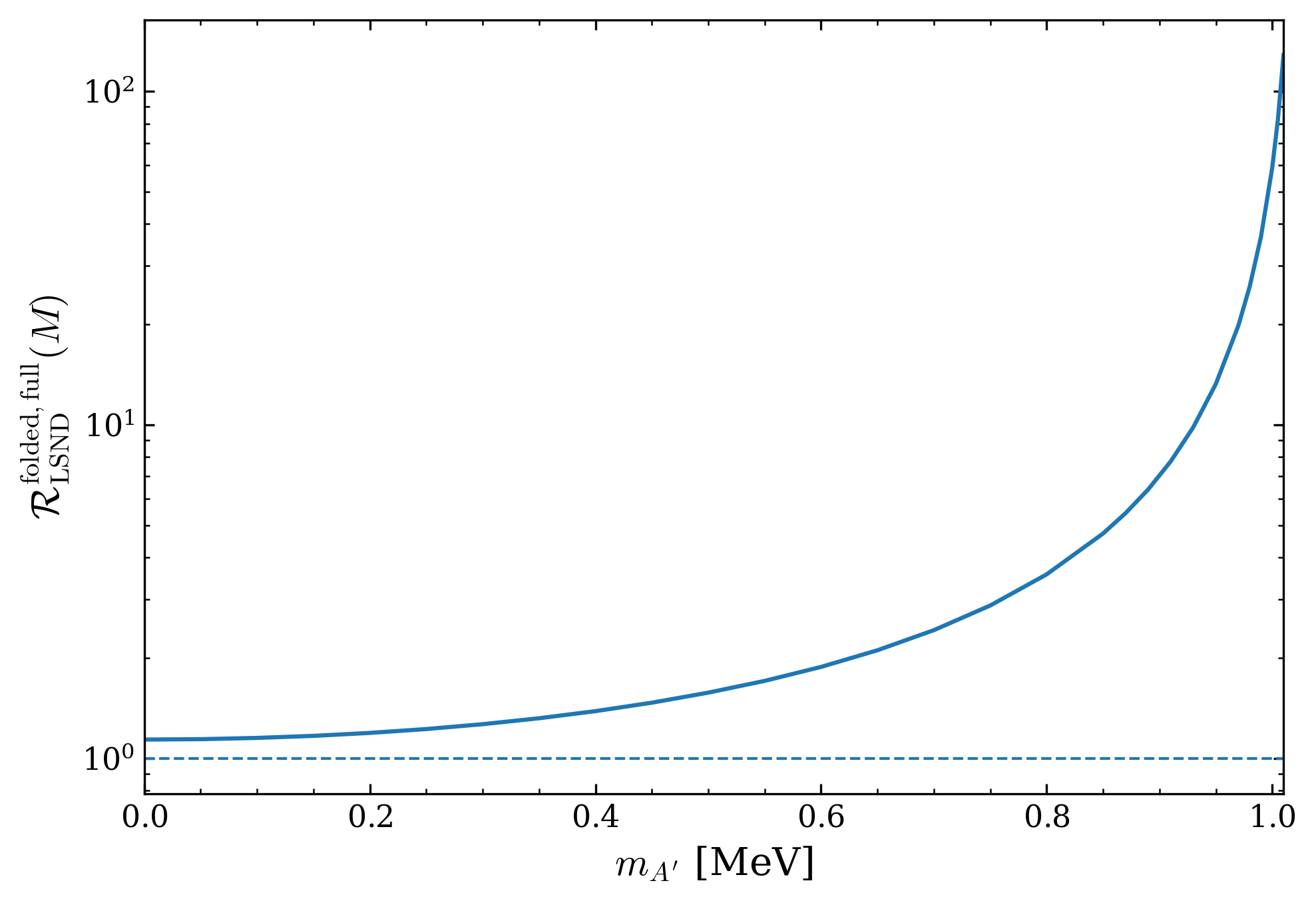}
 \caption{Spectrum-folded ratio of the nuclear-field pair-conversion rate to the dark-Compton rate,
 $\mathcal R_{\rm LSND}^{\rm folded,full}(M)$, in LSND as a function of dark-photon mass, assuming ideal full containment. Both channels are
 folded with the same reconstructed LSND spectrum. The dashed line marks equal rates. The curve
 is an interaction-rate comparison, not an LSND exclusion limit.
 At each mass, the pair rate uses the XCOM photon cross section multiplied by
 $\epsilon^2R_{T,{\rm exact}}^C(E,M)$.}
 \label{fig:lsndmass}
\end{figure}

To display how this comparison evolves across the subthreshold mass range, we also perform a mass scan using the exact finite-energy Dirac pair-conversion cross section at each mass, folded with the same reconstructed LSND proxy spectrum and XCOM normalization used above. The dark-Compton mass dependence is evaluated with the finite-mass tree-level result and folded with the same spectrum. The $M=1$ MeV point uses a higher-statistics exact input, also used for the spectral checks in Appendix~\ref{app:lsndrobust}, without rescaling the other mass points. Figure~\ref{fig:lsndmass} shows the resulting spectrum-folded ratio $\mathcal R_{\rm LSND}^{\rm folded,full}(M)$. Its denominator is the total dark-Compton rate on atomic electrons, whereas the energy-dependent enhancement factor for pair conversion is normalized to the rescaled real-photon pair-production cross section on carbon. The folded ratio remains of order unity in the photon-rescaling limit, approaching $1.14$ as $M\to0$. It rises to about $3.56$ at $M=0.8$ MeV and $13.26$ at $0.95$ MeV, reaches $59.03$ at $1.0$ MeV, and grows to about $128$ at $1.01$ MeV. The rapid rise near threshold therefore amplifies a channel that is already competitive with Compton scattering at small mass. For pair conversion alone, the spectrum-folded rate at $M=1$ MeV exceeds the photon-rescaling estimate by a factor of about 51.

For comparison, at $M=1$ MeV we retain the full-containment pair numerator and apply the
18--50 MeV cut only to the recoil-electron kinetic energy in the Compton channel. Incident dark
photons above 50 MeV then contribute to the Compton integral whenever the recoil electron passes
the cut. Folding with the same proxy spectrum gives
$I_{\rm DC}^{e\text{-only}}\simeq9.30\times10^{-4}$ barn and a pair-to-Compton ratio of about 34.
The difference between 34 and 59 illustrates the sensitivity of a detector-level reinterpretation
to the treatment of visible energy and containment. We do not use it as a statistical uncertainty
band.

The pair estimate above includes nuclear-field conversion on carbon. Pair conversion on the two
hydrogen nuclei in CH$_2$ and pair production in the field of atomic electrons are not included. Both
are positive contributions, so their omission makes the quoted pair-to-Compton comparison conservative
with respect to the pair numerator.

Equation~\eqref{eq:LSNDratio} is an interaction-rate result, not a revised LSND exclusion. It is
nevertheless useful to show how the result would scale with detector efficiency. For a long-lived
$A'$ in the LSND setup, production and detection each contribute a factor $\epsilon^2$, so the event
rate scales approximately as $\epsilon^4$. With negligible decay or upstream attenuation, consider
a Compton-only reference
bound $\epsilon_{\rm lim}^{\rm DC}$ and a combined-channel bound
$\epsilon_{\rm lim}^{\mathrm{DC}+\mathrm{pair}}$, constructed using the same source
normalization and spectrum, visible-energy and containment prescription,
event selections, and upper limit on the allowed signal count. At $M=1$ MeV,
adding the pair channel would illustratively give
\begin{equation}
 \epsilon_{\rm lim}^{\mathrm{DC}+\mathrm{pair}}\simeq
 \epsilon_{\rm lim}^{\rm DC}
 \left(1+59\frac{\mathcal{E}_{\rm pair}}{\mathcal{E}_{\rm DC}}\right)^{-1/4},
 \label{eq:LSNDrescale}
\end{equation}
where $\mathcal{E}_{\rm pair}$ and $\mathcal{E}_{\rm DC}$ are the efficiencies for the remaining
event selections, averaged with interaction-rate weights over the respective
full-containment reference-event distributions after the visible-energy
selections in Eqs.~\eqref{eq:LSNDpairfold} and~\eqref{eq:LSNDfold}
and taken to be independent of $\epsilon$. For $\mathcal{E}_{\rm pair}/\mathcal{E}_{\rm DC}=0.1$, $0.3$, and $1$, the
corresponding rescaling factors for the coupling limit are $0.62$, $0.48$, and $0.36$,
respectively, giving an illustrative strengthening of the coupling limit by
factors of about $1.6$, $2.1$, and $2.8$. These choices do not imply an upper bound on the
relative efficiency, which may exceed unity depending on the detector response and event
selection. An ${\cal O}(1)$ relative efficiency is an illustrative assumption. The
small pair opening angle suggests that the optical signals may overlap, but
it does not establish the efficiency relative to dark Compton scattering.
Determining that efficiency ratio requires an LSND-specific treatment of photon and lepton
containment, event reconstruction, angular selection, and PID. We therefore do not present
Eq.~\eqref{eq:LSNDrescale} as a new exclusion curve. It illustrates the possible strengthening
relative to the matched Compton-only
reference. Applying this rescaling to Ref.~\cite{PospelovTsai} requires matching its
event selections, containment treatment, and limit construction to those used here;
this correspondence has not been established.

\subsection{SND@LHC benchmark and medium effects}
\label{sec:snd}
Our previous SND@LHC proposal considered dark photons produced in forward LHC collisions predominantly
through $\pi^0\to\gamma A'$ \cite{SNDpaper}. For $M\ll m_{\pi^0}$ the yield scales approximately
as $\epsilon^2$ relative to the photon yield. SND@LHC is about 480 m downstream of the ATLAS
interaction point and is shielded
by approximately 100 m of rock. For conversion in the tungsten target, we follow the setup of our
previous study. The
earlier $N_\gamma\simeq10^{16}$ photon-proxy normalization for $150~{\rm fb}^{-1}$ is replaced
by the geometry-matched $\pi^0$-decay flux calculated below.
Let $\Sigma_\gamma^{\rm rock}$ and $\Sigma_\gamma^W$ denote the ordinary-photon pair-production
attenuation coefficients before LPM suppression in the upstream rock and tungsten target,
respectively, while $L_{\rm rock}$
and $L_W$ are the corresponding path lengths. We use
$\Sigma_\gamma^{\rm rock}=0.075~{\rm cm}^{-1}$, $L_{\rm rock}=10^4$ cm,
$\Sigma_\gamma^W=2.2~{\rm cm}^{-1}$, and $L_W=30$ cm. The corresponding ordinary-photon optical depths are
\begin{equation}
 \tau_\gamma^{\rm rock}\equiv\Sigma_\gamma^{\rm rock}L_{\rm rock}=750,
 \qquad
 \tau_\gamma^W\equiv\Sigma_\gamma^W L_W=66.
 \label{eq:photonopticaldepths}
\end{equation}

We use the ordinary-photon pair-production attenuation
coefficient inferred from the radiation length,
$\Sigma_\gamma\simeq 7/(9X_0)$, as the reference normalization.
The dark-photon attenuation is then estimated by applying our nuclear-field Born
enhancement and the phenomenological LPM suppression factor. This rescaling
assumes that electron-field pair production and higher-order Coulomb corrections,
which contribute to the photon reference but are not explicitly treated in our
Born calculation, do not significantly modify the dark-photon-to-photon ratio.

The single-atom Born enhancement $R_{T,\infty}^{\cal M}(M)$ does not by itself account for
medium-induced suppression of pair conversion at SND@LHC energies. As shown in Sec.~\ref{sec:pair},
the same reduced scale $a(x)$ that enhances the Born propagator also increases the formation length,
so multiple scattering during the formation process can be important. We estimate this effect using a
phenomenological extension of the Migdal treatment \cite{LandauPomeranchuk,Migdal,KleinLPM}, retaining
the standard real-photon functions while modifying their argument to reflect the mass-dependent
formation length. The scaling argument leading to Eq.~\eqref{eq:sLPM} motivates this modification,
but retaining the same functional forms at finite mass remains an assumption. Related LPM studies
in thermal dilepton production \cite{AGMZ2002} and dark-sector bremsstrahlung \cite{CleryKimusTytgat2026}
employ different approaches and do not derive this prescription for pair conversion in atomic matter.
We therefore also report a prescribed rate stress test below; it is not a controlled theory-uncertainty band.
Specifically, we modify the transverse high-energy kernel
of Eq.~\eqref{eq:KTKL} according to
\begin{equation}
 K_T^{\rm LPM}=
 \xi(s_{A'})\left[
 \phi(s_{A'})(x^2+y^2)|\mathbf V|^2+G(s_{A'})m_e^2S^2
 \right],
 \label{eq:KLPM}
\end{equation}
where $G$, $\phi$, and $\xi$ retain the same standard functional forms as in ordinary-photon pair
production. The finite-mass extension is made through their argument: the ordinary-photon Migdal
parameter $s_\gamma$ is replaced by a dark-photon parameter $s_{A'}$. Their explicit definitions and
limiting forms are collected in Appendix~\ref{app:migdal}.

The reason for this replacement is the change in the formation scale. For an ordinary photon, our
convention corresponds to
\begin{equation}
 s_\gamma=\sqrt{\frac{E_{\rm LPM}}{8Ex(1-x)\,\xi(s_\gamma)}}.
 \label{eq:sGamma}
\end{equation}
Here $E$ is the incident photon energy, and
$E_{\rm LPM}=m_e^4X_0/E_s^2$ is the characteristic LPM energy of the material,
where $X_0$ is the radiation length and
$E_s=m_e\sqrt{4\pi/\alpha}\simeq21.2~{\rm MeV}$.

For a timelike massive vector, the longitudinal momentum mismatch $q_z$ that determines the
formation length in Eq.~\eqref{eq:formation} contains the scale
$a(x)=m_e^2-M^2x(1-x)$ in place of $m_e^2$.
To motivate the mass dependence of the Migdal parameter, we use the formation length in the
absence of multiple scattering as a reference. In the near-collinear limit, where the
transverse-momentum terms in Eq.~\eqref{eq:formation} are negligible compared with $a(x)$,
this reference length scales as
\[
 \ell_f\sim\frac{2Ex(1-x)}{a(x)}\propto\frac{1}{a(x)}.
\]
The mean squared transverse momentum that multiple Coulomb scattering would impart over this
reference length scales as
\[
 \langle p_\perp^2\rangle_{\rm ms}\sim E_s^2\frac{\ell_f}{X_0}\propto\frac{1}{a(x)}.
\]
Parametrically, the Migdal parameter compares the effective mass-squared scale $a(x)$, which
appears alongside the squared transverse momentum in the high-energy electron-propagator
denominators, with the mean squared transverse momentum accumulated through multiple Coulomb
scattering:
\[
 s^2\sim\frac{a(x)}{\langle p_\perp^2\rangle_{\rm ms}}\propto a(x)^2.
\]
For an ordinary photon, $a(x)=m_e^2$, so this comparison involves the electron mass squared and
the accumulated mean squared transverse momentum. In the strong-suppression regime, the mean
squared transverse momentum estimated over the reference length can exceed the propagator scale.
The reference length then ceases to provide a self-consistent estimate of the formation length in
the medium. We use the parametric scaling $s\propto a(x)$ to motivate
$s_{A'}/s_\gamma\sim a(x)/m_e^2$ and adopt the following phenomenological finite-mass definition
\begin{equation}
 s_{A'}=
 \frac{a(x)}{m_e^2}
 \sqrt{\frac{E_{\rm LPM}}{8Ex(1-x)\,\xi(s_{A'})}} .
 \label{eq:sLPM}
\end{equation}
Here $E$ denotes the incident dark-photon energy. Equation~\eqref{eq:sLPM} defines the prescription
used in our numerical calculation. The scaling argument motivates the mass dependence of the
Migdal parameter, but does not establish that the standard Migdal suppression functions remain
valid at finite dark-photon mass.

In the photon limit the prescription reproduces the standard Migdal expression at leading-logarithmic accuracy. For tungsten at $M=0$, we checked six points spanning $10^{-3}\le E/E_{\rm LPM}\le100$. Retaining the finite-screening terms of the Born kernel gives a maximum $1.25\%$ difference from the standard leading-logarithmic result in the total suppression factor, with each result normalized to its own unsuppressed Born rate. This resolved difference is not an estimate of the theoretical uncertainty of the finite-mass extension. The prescription also recovers the single-atom Born kernel for $s_{A'}\to\infty$, where the helicity-flip function $G$, the helicity-conserving function $\phi$, and the common factor $\xi$ all approach unity.

To examine the threshold behavior of the medium-modified high-energy kernel, we first consider the helicity-flip term. At fixed incident energy and near symmetric energy sharing ($x\simeq1/2$), Eq.~\eqref{eq:sLPM} gives $\xi(s_{A'})s_{A'}^2\propto a^2$. For $s_{A'}\ll1$, the expansion $G(s_{A'})\simeq12\pi s_{A'}^2$ therefore gives $\xi(s_{A'})G(s_{A'})\propto a^2$. The separate condition $a\gg\mu^2$ holds for all $x$ in the numerical benchmarks below. It fixes the pre-asymptotic form of the single-atom transfer integral in Eq.~\eqref{eq:JSpre} but does not ensure that $s_{A'}$ is small. Where both conditions hold, the LPM-weighted helicity-flip contribution behaves as
\[
 \xi(s_{A'})G(s_{A'})J_S(a,\mu)\propto \ln(a/\mu^2)+{\cal O}(1),
 \qquad a\gg\mu^2,\quad s_{A'}\ll1,
\]
so the weighted helicity-flip contribution does not inherit the power divergence of the Born result. This logarithmic form is integrable over the finite pre-asymptotic domain relevant to the displayed SND@LHC benchmarks, although the small-argument expansion need not apply throughout that domain. On approaching still closer to threshold, where $a\ll\mu^2$, Eq.~\eqref{eq:largeQ} gives $I_S\to2\pi/a$ for momentum transfers of order the screening momentum. In the strict small-argument limit, the same prescription then yields $\xi G I_S\propto a$, again removing the power singularity. The helicity-conserving term has only an integrable logarithmic singularity after the transverse integrations in the screened Born limit. Its Migdal function vanishes linearly with its argument, while the common Migdal factor remains between one and two. The resulting weight therefore vanishes linearly with the propagator scale near symmetric energy sharing and suppresses even this logarithmic growth. Within the adopted high-energy prescription, the integrated transverse conversion rate thus remains finite as the threshold is approached at fixed incident energy. Contributions from the remaining phase space persist. The medium-modified rate remains a phenomenological estimate pending an all-orders calculation for an incident timelike vector.

For an elemental material ${\cal M}$ with screening scale $\mu_{\cal M}$
given by Eq.~\eqref{eq:screen}, we define the LPM suppression factor
directly from the two high-energy kernels,
\begin{equation}
 S_{\rm LPM}^{\cal M}(E,M)\equiv
 \frac{\displaystyle
 \int_0^1 dx\int d^2\mathbf r\,d^2\mathbf Q_\perp\,
 \dfrac{K_T^{\rm LPM}(E,M;x,\mathbf r,\mathbf Q_\perp)}
 {(Q^2+\mu_{\cal M}^2)^2}}
 {\displaystyle
 \int_0^1 dx\int d^2\mathbf r\,d^2\mathbf Q_\perp\,
 \dfrac{K_T(M;x,\mathbf r,\mathbf Q_\perp)}
 {(Q^2+\mu_{\cal M}^2)^2}} .
 \label{eq:SLPMdef}
\end{equation}
The medium-modified enhancement factor is
$R_{T,{\rm med}}^{\cal M}(E,M)\equiv R_{T,\infty}^{\cal M}(M)\,S_{\rm LPM}^{\cal M}(E,M)$.
Since $R_{T,\infty}^{\cal M}$ is normalized to the unsuppressed Born photon cross section,
the same normalization applies in the medium. In particular,
$R_{T,{\rm med}}^{\cal M}(E,0)=S_{\rm LPM}^{\cal M}(E,0)$, which need not equal unity.

For the effective rock, modeled as $41\%$ CaCO$_3$
and $59\%$ SiO$_2$ by mass, we sum the nuclear-field conversion
contributions from Ca, C, O, and Si. Let
$n_i=\rho w_i N_A/A_i$ denote the atomic number density of element $i$,
where $\rho$ is the rock mass density, $N_A$ is the Avogadro constant, and $w_i$ and $A_i$
are the mass fraction and molar mass of element $i$, respectively. We define the photon weights by
\begin{equation}
 \omega_i=\frac{n_i\sigma_{\gamma,i}^{\rm Born}}
 {\sum_jn_j\sigma_{\gamma,j}^{\rm Born}},
 \qquad \sum_i\omega_i=1.
 \label{eq:rockweights}
\end{equation}
Here $\sigma_{\gamma,i}^{\rm Born}$ is the
unsuppressed nuclear-field photon pair-production cross section for element $i$.
The photon weights are $0.2744$, $0.0271$, $0.3671$, and $0.3314$ for
Ca, C, O, and Si, respectively.
The Born and medium-modified enhancement factors for rock are then given by
\begin{equation}
 \begin{aligned}
 R_{T,\infty}^{\rm rock}(M)&=\sum_i\omega_iR_{T,\infty}^{i}(M),\\
 R_{T,{\rm med}}^{\rm rock}(E,M)
 &=\sum_i\omega_iR_{T,\infty}^{i}(M)S_{\rm LPM}^{i}(E,M),
 \end{aligned}
 \label{eq:rockmix}
\end{equation}
and the effective rock suppression factor is defined by
$S_{\rm LPM}^{\rm rock}(E,M)\equiv
R_{T,{\rm med}}^{\rm rock}(E,M)/R_{T,\infty}^{\rm rock}(M)$.
Each element retains its own screening scale and $\xi$ function,
while all constituents share the same bulk-rock $E_{\rm LPM}$.
In our convention
$E_{\rm LPM}\simeq7.7~{\rm TeV/cm}\times X_0$, giving approximately $2.7$ TeV for tungsten
($X_0\simeq0.354$ cm) and $80$ TeV for the effective rock ($X_0\simeq10.4$ cm). A shorter radiation
length corresponds to stronger multiple scattering over a fixed formation length, so tungsten exhibits
substantially stronger LPM suppression than rock. For example, at $M=1$ MeV and $E=1$ TeV the
calculated suppression factors relative to the single-atom Born result are about 0.23 in tungsten and
0.83 in rock.

To calculate the incident dark-photon flux, we use the 13.6 TeV table of forward $\pi^0$ production generated with EPOS-LHC \cite{EPOSLHC} and distributed with the Forward Experiment Sensitivity Estimator (FORESEE) \cite{FORESEE}. At each dark-photon mass we integrate the isotropic $\pi^0\to\gamma A'$ decay with exact two-body kinematics and $\operatorname{Br}(\pi^0\to\gamma A')/\epsilon^2=2B_{\gamma\gamma}(1-M^2/m_{\pi^0}^2)^3$, where $B_{\gamma\gamma}\equiv\operatorname{Br}(\pi^0\to\gamma\gamma)\simeq0.99$ as in Ref.~\cite{SNDpaper}. We use the nominal target footprint $8<X_{\rm det}<47$ cm and $15.5<Y_{\rm det}<54.5$ cm at $z=480$ m \cite{KlingNevay}, where $X_{\rm det}$ and $Y_{\rm det}$ are the horizontal and vertical coordinates relative to the collision axis. We assume a point source, zero crossing angle, and uniform production azimuth. The rectangular acceptance differs from the full-azimuth pseudorapidity selection $7.2<\eta<8.4$.

For a given integrated luminosity, we define the accepted production
coefficient $\mathcal N_{A'}(M)$ such that $\epsilon^2\mathcal N_{A'}(M)$
is the expected number of dark photons within the rectangular acceptance
of SND@LHC before attenuation in rock. The same calculation gives their
normalized energy distribution $f_{\rm SND}(E;M)$, with
$\int dE\,f_{\rm SND}(E;M)=1$. For $M=1$ MeV and $150~{\rm fb}^{-1}$ we obtain $\mathcal N_{A'}\simeq2.41\times10^{15}$ and $\langle E_{A'}\rangle\simeq211$ GeV, with 98.8\% above 10 GeV and 64.0\% above 100 GeV. This is a $\pi^0$-channel benchmark for the stated geometry, not a measurement of the flux or a run-dependent beam simulation. At these energies the microscopic Born conversion factor is evaluated in the strict high-energy limit. The energy dependence of the medium response is retained through $s_{A'}(E)$ and the subsequent folding. In contrast, the LSND calculation uses the exact finite-energy Dirac cross section directly.

For $\pi^0\to\gamma A'$, we obtain $f_L$ at each laboratory energy by projecting the boosted
transverse states onto helicity zero along the laboratory dark-photon momentum and averaging
the resulting probability over accepted decays. The flux-averaged longitudinal fractions
$\langle f_L\rangle$ are $2.88\times10^{-4}$ and $2.94\times10^{-4}$ at $M=1.00$ and $1.01$ MeV,
respectively. Assuming independent propagation, we multiply the rock survival and tungsten
conversion probabilities for each polarization at fixed energy. We sum these products with
weights given by the incident polarization fractions at that energy.
We test the longitudinal response using the kernel
$\xi(s_{A'})G(s_{A'})K_L$, and alternatively by multiplying the longitudinal
Born rate by the transverse suppression factor $S_{\rm LPM}^{\cal M}$ or by unity,
while keeping the transverse medium prescription fixed.
Including the energy-dependent helicity populations in propagation and conversion,
these three choices shift the quoted ten-interaction boundaries by less than
$0.02\%$ at the two masses and luminosities.
This supports the transverse-only benchmark within these specified prescriptions.

We neglect dark-photon decay in flight. Even if we take the three-photon width to be 200 times the Euler--Heisenberg estimate of Ref.~\cite{McDermott}, as an allowance for the near-threshold enhancement, decay over 480 m reduces the spectrum-integrated signal by less than $1\%$ at every boundary quoted below, including those obtained with photon rescaling. We fold the product of the survival probability through the upstream rock and the conversion probability in the tungsten target with the accepted dark-photon spectrum to obtain the expected number of signal interactions,
\begin{align}
 N_{\rm sig}=\mathcal N_{A'}(M)\epsilon^2\int dE\,f_{\rm SND}(E;M)\,
 &\exp[-\tau_\gamma^{\rm rock}R_{T,{\rm med}}^{\rm rock}(E,M)\epsilon^2]
 \nonumber\\
 &\times\left\{1-\exp[-\tau_\gamma^W R_{T,{\rm med}}^W(E,M)\epsilon^2]\right\}.
 \label{eq:yieldLPM}
\end{align}
Here $\epsilon^2\mathcal N_{A'}(M)$ is the accepted dark-photon production before attenuation,
the first exponential is the survival probability through rock, and the bracket is the conversion
probability in tungsten. The $3~{\rm ab}^{-1}$ results multiply $\mathcal N_{A'}$ by 20 while retaining
the same geometry and material model; they are not an upgraded-detector simulation. We retain
the optical depths in Eq.~\eqref{eq:photonopticaldepths} and the rock composition of
Ref.~\cite{SNDpaper}.
At the adopted density $\rho=2.5~{\rm g\,cm}^{-3}$, the absolute screened-Born
photon sum for this mixture is
$\sum_i n_i\sigma_{\gamma,i}^{\rm Born}=0.06788~{\rm cm}^{-1}$.
The macroscopic input $\Sigma_\gamma^{\rm rock}=0.075~{\rm cm}^{-1}$ is therefore
an externally adopted photon normalization, corresponding to a factor of
about $1.105$ relative to this sum; the microscopic calculation supplies the
enhancement ratios multiplying that input.

At small mixing the upstream attenuation is negligible and the lower boundary is controlled by
the spectrum-averaged tungsten enhancement. At $M=1.00$ MeV, the single-atom values
$R_{T,\infty}^{W}=25.65$ and $R_{T,\infty}^{\rm rock}=27.78$ become spectrum-averaged values
14.48 and 27.09 after LPM suppression. At 1.01 MeV the corresponding values are
18.47 and 52.38, rather than the single-atom values 52.68 and 58.61.
Thus suppression averaged over the incident spectrum is stronger in tungsten than in rock.

\begin{figure}[!t]
 \centering
 \includegraphics[width=.78\textwidth]{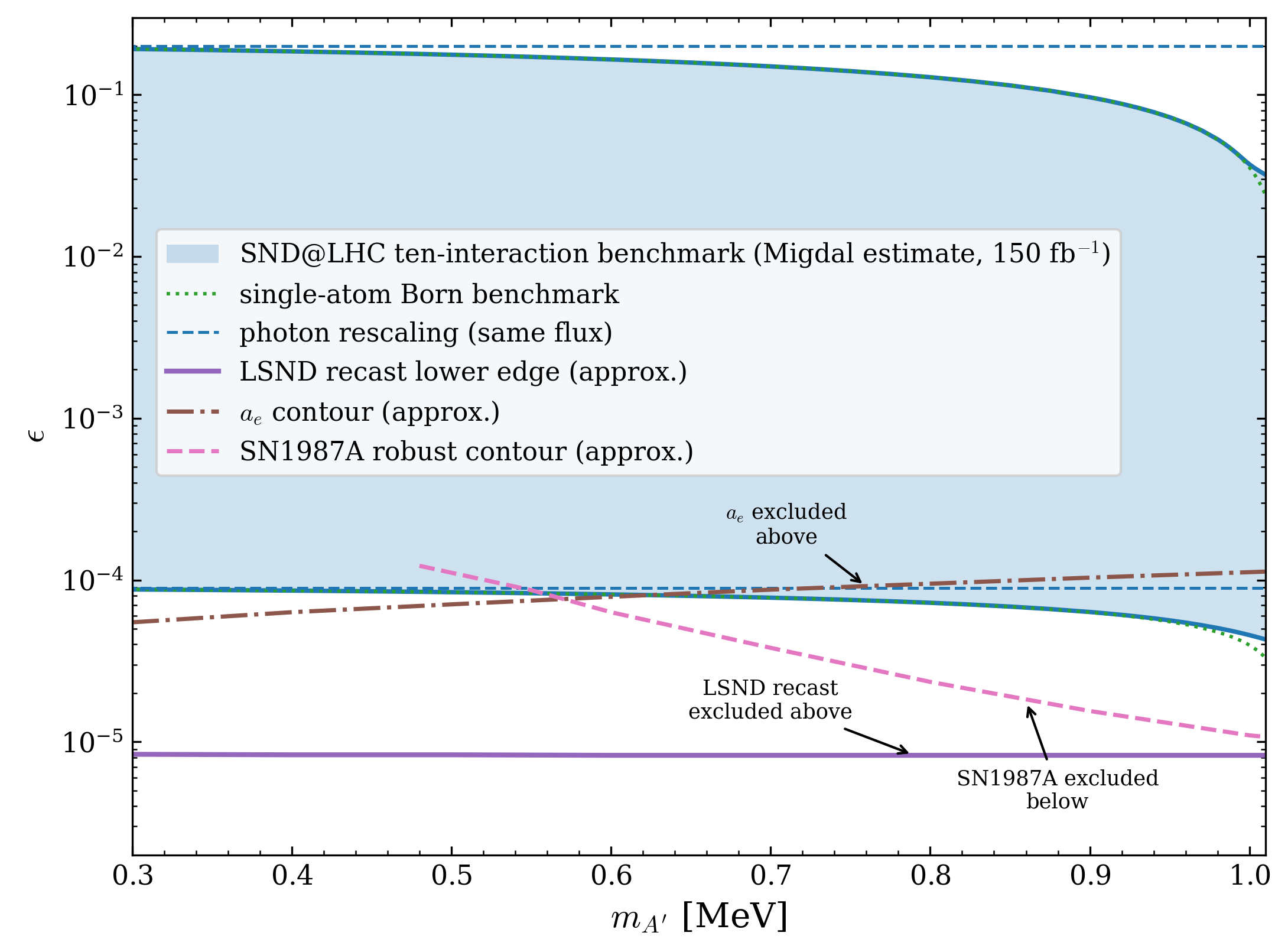}
 \caption{SND@LHC ten-interaction benchmark for $150~{\rm fb}^{-1}$.
 The Migdal-based medium estimate (shaded region), screened single-atom Born result
 (dotted curves), and photon rescaling (blue dashed curves) use the same accepted $\pi^0$-decay flux.
 The LSND recast, $a_e$, and robust SN1987A contours were digitized from
 Fig.~2 of Ref.~\cite{PospelovTsai}, with supernova inputs from Refs.~\cite{ChangSN,HardyLasenby}.
 The estimated digitization uncertainty is of order 10\% in $\epsilon$.
 These contours are shown for comparison only.
 The source figure shows no upper edge for the LSND exclusion and displays the SN1987A
 contour only for $M\gtrsim0.48$~MeV.}
 \label{fig:sens}
\end{figure}

We retain the criterion of ten signal interactions used in Ref.~\cite{SNDpaper}. It defines an
indicative phenomenological benchmark, not a confidence-level limit or a precision medium
prediction. Because the signal first rises with $\epsilon$ and then falls as upstream conversion
becomes strong, Eq.~\eqref{eq:yieldLPM} has lower and upper ten-interaction
boundaries. With the matched flux they are
\begin{align}
 4.56\times10^{-5}\lesssim\epsilon\lesssim3.72\times10^{-2}
 &&(M=1.00~{\rm MeV},~150~{\rm fb}^{-1}),\\
 2.16\times10^{-5}\lesssim\epsilon\lesssim4.01\times10^{-2}
 &&(M=1.00~{\rm MeV},~3~{\rm ab}^{-1}),\\
 4.29\times10^{-5}\lesssim\epsilon\lesssim3.21\times10^{-2}
 &&(M=1.01~{\rm MeV},~150~{\rm fb}^{-1}),\\
 2.03\times10^{-5}\lesssim\epsilon\lesssim3.53\times10^{-2}
 &&(M=1.01~{\rm MeV},~3~{\rm ab}^{-1}).
\end{align}
For comparison, setting both conversion factors to unity while retaining the same accepted production
flux gives $8.90\times10^{-5}\lesssim\epsilon\lesssim0.199$ for $150~{\rm fb}^{-1}$ and
$4.21\times10^{-5}\lesssim\epsilon\lesssim0.210$ for $3~{\rm ab}^{-1}$ at $M=1$ MeV.
The photon-rescaling reference curves in Fig.~\ref{fig:sens} are recalculated with the matched
flux in place of the original $10^{16}$ normalization. Enhanced conversion lowers the small-mixing
edge by about a factor of two near 1 MeV, but also lowers the high-mixing edge by more than a
factor of five. At the upper edge, rock attenuation preferentially selects the high-energy tail of
the accepted spectrum, where LPM suppression is appreciable. We therefore fold the product of the
energy-dependent rock-survival and tungsten-conversion probabilities with the accepted spectrum.
We assume neither a spectrum-averaged attenuation factor nor saturated tungsten conversion.

These intervals should not be interpreted as discovery reach into presently unexcluded parameter space of the minimal kinetically mixed model. According to the constraint compilation of Ref.~\cite{PospelovTsai}, the SND@LHC benchmark shown in Fig.~\ref{fig:sens} lies within the combined exclusion of the minimal model from the phenomenological LSND recast and $a_e$ throughout the displayed mass range. The pair-conversion result of Sec.~\ref{sec:lsnd} illustrates a possible strengthening relative to a matched Compton-only reference. Applying it to the published LSND recast requires the selection and limit-construction matching discussed there. Within the minimal model, SND@LHC could independently test the existing constraints with higher incident energies and different experimental systematics. If nonminimal dynamics evades the low-energy bounds while preserving the high-energy flux, the same benchmark would instead characterize direct sensitivity to the conversion dynamics and to the competition between mass enhancement and medium suppression. We do not construct such a nonminimal scenario. The present cold atomic-field calculation also does not address supernova cooling or trapping, which require the relevant plasma response.

The ten-interaction criterion is also not a background-free discovery threshold. Run~3 design studies for SND@LHC at $150~{\rm fb}^{-1}$ predict about 1395 charged-current (CC) and 450 neutral-current (NC) neutrino interactions in the target, including roughly 235 $\nu_e$ and 120 $\bar\nu_e$ CC events \cite{SNDTP}. These raw interaction yields precede any dark-photon selection. In $68.6~{\rm fb}^{-1}$ of data collected in 2022 and 2023, SND@LHC selected nine neutrino-interaction candidates without a reconstructed muon. The sample is expected to consist mainly of $\nu_e$ CC and NC events \cite{SNDNoMuon}. A simple luminosity rescaling gives roughly twenty candidates passing that neutrino selection at $150~{\rm fb}^{-1}$. This number provides a reference scale for the selected neutrino sample. The ten signal interactions are counted before selection, so the two counts cannot be used to infer a signal-to-background ratio.

Electrons in $\nu_e$ CC interactions can carry several hundred GeV, overlapping the dark-photon energy scale ($\langle E_{A'}\rangle\simeq211$ GeV at $M=1.00$ MeV). Assessing the discriminating power of energy requires reconstructed signal and background spectra under common selection criteria. A pair-conversion signal is characterized by an isolated electromagnetic vertex with no primary hadronic activity. The absence of vertex-associated hadronic activity could help distinguish the signal from $\nu_e$ CC and NC events, with the longitudinal shower-start distribution providing additional information. A dedicated detector simulation is required to turn these observables into a background estimate.

The model uncertainties considered here arise from the treatment
of the medium and the atomic field. The fourth-root dependence on the conversion factor
limits the shift in the lower edge. At $M=1$ MeV and $150~{\rm fb}^{-1}$,
removing LPM suppression gives a lower boundary of $3.96\times10^{-5}$, the nominal treatment gives
$4.56\times10^{-5}$, and a stress test in which the nominal tungsten medium enhancement is reduced
by a further factor of two gives $5.43\times10^{-5}$. Thus these prescribed order-one variations
of the medium rate move the lower edge from about $13\%$ below to $19\%$ above
the nominal value. This fourth-root stability of a coupling boundary does not establish
percent-level accuracy of the conversion rate or validate the finite-mass Migdal functions.
The upper edge is sensitive to energy-dependent propagation through rock
and the surviving high-energy tail. The theoretical uncertainty in the
finite-mass LPM prescription remains unquantified, so the competition
between mass enhancement and medium suppression should be regarded
as indicative.

Varying the single-scale screening momentum by a factor of two changes $R_{T,\infty}^{W}(1~{\rm MeV})$
by roughly ten percent. For Pb at $M=1$ MeV and $E=400$ MeV, we analytically continue the
transverse point-Coulomb expressions of
Ref.~\cite{IvanovMelnikov} to the timelike virtuality of the on-shell dark photon.
Normalizing each result to the corresponding real-photon cross section, we obtain an enhancement
of $60.1606$ at Born level and $61.5047$ to all orders in $Z\alpha$. The $2.23$\% shift
relative to the point-Coulomb Born result cannot be applied directly to the screened Pb benchmark.
This calculation also leaves the mutual final-state $e^+e^-$ interaction undetermined.

We estimate the effect of mutual Coulomb attraction between the final-state
leptons separately with a factorized Sommerfeld--Sakharov diagnostic \cite{Sakharov}. In the
high-energy variables, the squared invariant mass of the pair and
the speed of either lepton in the pair rest frame are, respectively,
\begin{equation}
 s_{ee}=(p_++p_-)^2\simeq\frac{m_e^2+\mathbf r^2}{x(1-x)},
 \qquad
 \beta=\sqrt{1-\frac{4m_e^2}{s_{ee}}},
 \label{eq:seebeta}
\end{equation}
and we multiply the integrand for $\sigma_T^\infty$
in Eq.~\eqref{eq:reducedxs} by
\begin{equation}
 \mathcal{F}_{\rm S}(\beta)=\frac{\zeta}{1-e^{-\zeta}},\qquad \zeta=\frac{\pi\alpha}{\beta}.
 \label{eq:sakharov}
\end{equation}
Folding this factor over the screened high-energy single-atom kernel increases
the absolute tungsten rate by $4.1$\% at $M=1.00$ MeV and $5.3$\% at $M=1.01$ MeV. The
ordinary-photon reference receives a $1.5$\% correction from the same final-state attraction, so
the photon-normalized high-energy enhancement $R_{T,\infty}^{W}$ changes by only $2.6$\% and
$3.8$\%, respectively. In the single-atom benchmark, these shifts would move
the small-mixing boundary by less than about one percent because
it scales as the inverse fourth root of the conversion enhancement.
Applying this estimate to the medium-modified boundary would require the same
fractional changes in the spectrum-averaged enhancement after LPM suppression. Both corrections
depend on the lepton energy sharing, and their combined effect has not been evaluated here. We
do not absorb this diagnostic into the central curves because
the multiplicative factorization does not constitute a
distorted-wave calculation in the screened nuclear field.

\section{Conclusions}
\label{sec:conclusions}
A subthreshold massive vector is not simply a weakly coupled real photon when it converts in matter.
Our polarization-resolved calculation of $A'Z\to e^+e^-Z$ retains the full mass dependence and
provides an exact finite-energy result within the screened static-source Born model. Its
high-energy reduction explains the mass enhancement through
$a(x)=m_e^2-M^2x(1-x)$. The screened helicity-flip contribution has a logarithmically modified
$\delta^{-3/2}$ pre-asymptotic behavior for $\mu^2\ll\delta\ll m_e^2$, crossing to
$\delta^{-1/2}$ only for $\delta\ll\mu^2$, where $\delta=m_e^2-M^2/4$ and $\mu$ is the atomic
screening scale. The $1.00$--$1.01$ MeV tungsten benchmarks lie in
the former region, not at the ultimate asymptote.

For LSND, we compare nuclear-field pair conversion on carbon
with total dark Compton scattering on the eight electrons per CH$_2$ unit in our mineral-oil model. We assume a purely
transverse incident dark-photon flux and ideal full containment in both channels. We fold both
interaction rates with the reconstructed LSND proxy spectrum over the 18--50 MeV visible-energy
window. The pair-to-Compton
interaction-rate ratio is ${\cal O}(1)$ in the photon-rescaling limit, rises above
three by $M\simeq0.8$ MeV, and reaches about 59 at $M=1$ MeV. The finite mass
thus selectively enhances a pair-conversion channel
that is already competitive at small mass. This channel
was absent from the detector treatment in Ref.~\cite{PospelovTsai}.
A revised LSND exclusion would require relative containment, angular selection,
reconstruction, and PID efficiencies for the two channels.

For SND@LHC, our phenomenological extension of Migdal's treatment uses the pair-formation length to estimate how multiple scattering competes with the same mass enhancement. Using the flux of dark photons from $\pi^0$ decay within the detector acceptance, we obtain a spectrum-averaged tungsten enhancement of about 14.48 after LPM suppression, compared with the single-atom value of 25.65. Both enhancement factors are normalized to the product of the squared mixing parameter and the unsuppressed real-photon Born cross section for nuclear-field pair production in tungsten. We estimate at least ten signal interactions for $4.56\times10^{-5}\lesssim\epsilon\lesssim3.72\times10^{-2}$ at an integrated luminosity of $150~{\rm fb}^{-1}$, assuming negligible decay losses in flight. These results refer to $M=1$ MeV. According to the constraint compilation of Ref.~\cite{PospelovTsai}, this benchmark lies within the combined exclusion of the minimal model. SND@LHC could test these constraints independently at higher incident energies and with different experimental systematics. A direct signal interpretation in the excluded region requires additional model assumptions. The ten-interaction criterion defines neither a confidence-level limit nor a background-free discovery threshold.

The microscopic calculation and LSND interaction-rate reassessment are distinct from the
phenomenological SND@LHC medium estimate. A factorized final-state Coulomb diagnostic changes the
photon-normalized high-energy enhancement $R_{T,\infty}^{W}$ by only $2.6$--$3.8$\% at the two
tungsten benchmarks, but a full
higher-order treatment remains desirable. Precision predictions also require refined atomic form
factors, a dedicated finite-mass medium calculation, and detector-specific background and efficiency
studies. The weak fourth-root sensitivity of a small-mixing boundary to rate changes should not be
confused with control of those theoretical and experimental errors.

\acknowledgments
\begin{samepage}
We acknowledge the use of GPT-6.2 (OpenAI) and Claude Opus 5.5 (Anthropic) to assist with 
the calculations in this work.
All AI-assisted analyses and numerical results were independently checked and verified by the authors,
who take full responsibility for the scientific content presented here.
This work was partially supported by access to OpenAI models provided through the ChatGPT for Academic Researchers program,
and by the Basic Science Research Program through the National Research Foundation of Korea (NRF)
funded by the Ministry of Science and ICT under Grant Nos. RS-2021-NR059413 (K.Y.L.),
RS-2026-25602984 (Y.G.K.), and RS-2025-24222969 (S.-h.N.).
\par\end{samepage}

\appendix
\section{Cross-section normalization and finite-energy phase space}
\label{app:norm}
For the external-field process in Eq.~\eqref{eq:reaction}, keep first a heavy target of mass $m_N$
with relativistically normalized states. To leading order in $1/m_N$, its elastic current supplies the
static Coulomb source and the target-mass factors cancel between the flux and final-state measure.
The resulting differential cross section is
\begin{equation}
 d\sigma_\lambda=
 \frac{1}{2\kappa}
 \sum\nolimits_{\text{final spins}}|\mathcal{A}_\lambda|^2\,
 (2\pi)\delta(E-E_+-E_-)\,
 \frac{d^3\mathbf p_-}{(2\pi)^3\,2E_-}
 \frac{d^3\mathbf p_+}{(2\pi)^3\,2E_+},
 \label{eq:exactphase}
\end{equation}
where $\kappa=|\mathbf k|=\sqrt{E^2-M^2}$. The static source absorbs three-momentum but, in the
infinite-mass approximation, no energy. The external-field normalization is contained in
$V(\mathbf q)$ of Eq.~\eqref{eq:screen}.

At fixed transverse momentum, the absolute Jacobian on each longitudinal branch satisfies
\begin{equation}
 \frac{1}{2E_\pm}
 \left|\frac{\partial p_{\pm z}}{\partial E_\pm}\right|
 =\frac{1}{2|p_{\pm z}|}.
\end{equation}
The energy-conservation delta function removes the electron-energy integral.
With $E_+=xE$ and $E_-=yE$, the remaining longitudinal measure on each branch is
$E\,dx/(4|p_{+z}p_{-z}|)$. Combining this with the incident flux factor and the squared amplitude
in Eq.~\eqref{eq:bornM} gives the coefficient $1/(4\pi^2)$ in Eq.~\eqref{eq:exactxs}. The
longitudinal transfer $q_z=\kappa-p_{+z}-p_{-z}$ is fixed by momentum conservation and is retained
exactly.

In the high-energy reduction it is convenient to replace the two transverse final-state momenta
by $\mathbf Q_\perp=\mathbf p_{+\perp}+\mathbf p_{-\perp}=-\mathbf q_\perp$ and $\mathbf r=y\mathbf p_{+\perp}-x\mathbf p_{-\perp}$.
The finite-$E$ reduction replaces the exact Dirac tensor and phase space by their
leading high-energy forms and extends both transverse integration domains to the full planes. It
retains the leading nonzero $q_z$ in Eq.~\eqref{eq:qzHE} and the physical
energy-fraction endpoints. Taking $E\to\infty$ then yields
Eq.~\eqref{eq:reducedxs} with $q_z\to0$ and $x\in(0,1)$. Each
transverse integration continues to extend over $\mathbb R^2$.

\section{Transverse integral controlling the threshold limit}
\label{app:is}
For the helicity-flip contribution we start, at fixed $x$ and with $a=a(x)>0$, from
\begin{equation}
 S=\frac{1}{d_+}-\frac{1}{d_-}
 =\frac{1}{(\mathbf r+x\mathbf Q_\perp)^2+a}
 -\frac{1}{(\mathbf r-y\mathbf Q_\perp)^2+a},
 \qquad x+y=1,
\end{equation}
as in Eq.~\eqref{eq:Sdef}. By translation and rotation invariance, $I_S$ at fixed $a$ depends
only on $Q=|\mathbf Q_\perp|=|\mathbf q_\perp|$. To evaluate it, we use the
Feynman-parameter identity
\begin{equation}
 \frac{1}{d_+d_-}=\int_0^1du\,\frac{1}{[ud_++(1-u)d_-]^2},
\end{equation}
and the two-dimensional integral
\begin{equation}
 \int\frac{d^2\boldsymbol\ell}{(\boldsymbol\ell^2+\Delta)^2}=\frac{\pi}{\Delta}.
\end{equation}
To apply these identities, we expand
$S^2=d_+^{-2}+d_-^{-2}-2/(d_+d_-)$. The first two terms each
integrate to $\pi/a$ after a shift of the integration variable. For the
mixed term, the combined denominator can be written as
\[
 ud_++(1-u)d_-
 =\bigl[\mathbf r+(u-y)\mathbf Q_\perp\bigr]^2
  +a+u(1-u)Q^2,
\]
where $x+y=1$ has been used.
Shifting to $\boldsymbol\ell=\mathbf r+(u-y)\mathbf Q_\perp$
and applying the integral above with $\Delta=a+u(1-u)Q^2$ gives
\[
 \begin{aligned}
 \int\frac{d^2\mathbf r}{d_+d_-}
 &=\int_0^1du\int\frac{d^2\boldsymbol\ell}
 {\bigl[\boldsymbol\ell^2+a+u(1-u)Q^2\bigr]^2}\\
 &=\pi\int_0^1du\,\frac{1}{a+u(1-u)Q^2}.
 \end{aligned}
\]
Combining the three contributions, we obtain
\begin{equation}
 I_S(Q,a)=\frac{2\pi}{a}
 -2\pi\int_0^1du\,\frac{1}{a+u(1-u)Q^2}.
\end{equation}
The remaining parameter integral is elementary and yields Eq.~\eqref{eq:IS},
\begin{equation}
 I_S(Q,a)=\frac{2\pi}{a}
 \left[
 1-\frac{4\,{\rm asinh}\!\left(\frac{Q}{2\sqrt{a}}\right)}
 {(Q/\sqrt{a})\sqrt{4+Q^2/a}}
 \right].
\end{equation}
For $Q^2\ll a$ this expression vanishes as $Q^2$, reflecting the cancellation of the two
Bethe--Heitler contributions at zero transverse transfer. As $M\to2m_e^-$ and $x\to1/2$, $a\to0$
while the characteristic transfer remains $Q\sim\mu$, so that
$Q^2/a\to\infty$ and $I_S\to2\pi/a$, as used in Sec.~\ref{sec:threshold}.

\paragraph{Screened transfer integral and the pre-asymptotic logarithm.}
We now include the screened Coulomb weight and derive the
momentum-transfer integral that underlies the pre-asymptotic result in
Sec.~\ref{sec:threshold}.
The Feynman-parameter form above also permits the $Q$ integral to be done analytically.
With $\chi(u)=u(1-u)$, define
\begin{equation}
 H(z)=\frac{\ln(1/z)-1+z}{(1-z)^2},\qquad H(1)=\frac12.
 \label{eq:Htransfer}
\end{equation}
For $0<u<1$, we have
\begin{equation}
 \int_0^\infty
 \frac{Q^2\,d(Q^2)}{(Q^2+\mu^2)^2[a+\chi(u)Q^2]}
 =\frac{1}{a}\,H\!\left(\frac{\chi(u)\mu^2}{a}\right).
\end{equation}
Applying this identity to Eq.~\eqref{eq:JSdef} with the parameter integral for $I_S$ gives the exact
representation
\begin{equation}
 J_S(a,\mu)=\frac{2\pi^2}{a^2}\int_0^1du\,\chi(u)
 H\!\left(\frac{\chi(u)\mu^2}{a}\right).
 \label{eq:JSexact}
\end{equation}
For $a\gg\mu^2$, $H(z)=\ln(1/z)-1+{\cal O}(z\ln(1/z))$.
Since $\int_0^1du\,\chi=1/6$ and
$\int_0^1du\,\chi\ln\chi=-5/18$, this yields Eq.~\eqref{eq:JSpre}.
To leading order in the hierarchy $\mu^2\ll\delta\ll m_e^2$, the near-symmetric
$x$ integral is
\begin{equation}
 m_e^2\int_0^1 dx\,J_S(a(x),\mu)
 \simeq\frac{\pi^3m_e^2}{6M\delta^{3/2}}
 \left[\ln\frac{\delta}{\mu^2}+2\ln2-\frac13\right].
 \label{eq:flipprecoefficient}
\end{equation}
This result follows from taking $M(x-1/2)/\sqrt{\delta}$ as the integration variable and
extending its limits to $\pm\infty$, which is justified for $\delta\ll m_e^2$.
Corrections from the finite endpoints and from $\mu^2/a$ are not included in this leading
hierarchical expression. For $a\ll\mu^2$, instead, the dominant
transfer region satisfies $Q^2\sim\mu^2\gg a$, so that
$I_S\to2\pi/a$ and hence $J_S\simeq2\pi^2/(a\mu^2)$.
Near threshold, $a(x)=\delta+M^2(x-\tfrac12)^2$, and the subsequent
$x$ integration therefore scales as
$\int dx/a(x)\propto\delta^{-1/2}$, yielding the ultimate screened behavior.

For a numerical cross-check, the helicity-conserving transverse integral can be written as
\begin{align}
 I_V(Q,a)&\equiv\int d^2\mathbf r\,|\mathbf V|^2
 =\pi\left[\left(\frac{Q^2}{a}+2\right)F\!\left(\frac{Q^2}{a}\right)-2\right],\\
 J_V(a,\mu)&\equiv\int\frac{d^2\mathbf Q_\perp}{(Q^2+\mu^2)^2}I_V(Q,a)
 =\frac{\pi^2}{a}\int_0^1du\,[1-2\chi(u)]
 H\!\left(\frac{\chi(u)\mu^2}{a}\right).
 \label{eq:JVexact}
\end{align}
Thus the strict high-energy transverse cross section is proportional to $\int_0^1dx\{(x^2+y^2)J_V+m_e^2J_S\}$. At fixed nonzero momentum transfer, the helicity-conserving integral over relative transverse momentum grows logarithmically as the propagator scale tends to zero. The screened transfer weight has a finite integral and a finite logarithmic moment, so the subsequent transfer integration preserves this logarithmic dependence. At threshold the propagator scale vanishes quadratically in the displacement from equal energy sharing. The resulting logarithmic singularity is therefore integrable over the energy fraction. Direct integration of these expressions reproduces the quoted strict $E\to\infty$ screened-Born benchmarks for tungsten and lead to better than $2\times10^{-4}$ relative accuracy.

\section{Migdal functions used in the LPM correction}
\label{app:migdal}
For completeness, this appendix states the convention used for the LPM functions in
Sec.~\ref{sec:snd}. For an elemental material with nuclear charge number $Z$, define
\begin{equation}
 s_1\equiv\frac{Z^{2/3}}{184^2},
 \qquad
 \xi(s)=
 \begin{cases}
 2, & s\le s_1,\\
 1+\dfrac{\ln s}{\ln s_1}, & s_1<s<1,\\
 1, & s\ge1.
 \end{cases}
 \label{eq:xidef}
\end{equation}
For each element, we retain the real-photon value of $s_1$ at finite $M$.
The Migdal functions are normalized so that they approach unity in the Bethe--Heitler limit,
\begin{align}
 G(s)&=48s^2\left[
 \frac{\pi}{4}-\frac12\int_0^\infty dt\,
 e^{-st}\frac{\sin(st)}{\sinh(t/2)}
 \right],
 \label{eq:Gmigdal}\\
 \phi(s)&=12s^2\int_0^\infty dt\,
 e^{-st}\sin(st)\coth(t/2)-6\pi s^2.
 \label{eq:phimigdal}
\end{align}
With these conventions $G(s),\phi(s)\to1$ for $s\to\infty$, while for $s\ll1$,
\begin{equation}
 G(s)\simeq12\pi s^2,
 \qquad
 \phi(s)\simeq6s(1-\pi s).
 \label{eq:migdalasymptotics}
\end{equation}
These are the standard Migdal functions used in high-energy pair-production calculations
\cite{LandauPomeranchuk,Migdal,KleinLPM}. Equation~\eqref{eq:sLPM} is implicit because $\xi$ depends on $s_{A'}$; in the
numerical calculation it is solved iteratively at each $E$, $x$, mass, and elemental material. The
rock result is then obtained by combining the elemental Ca, C, O, and Si contributions with the
photon-attenuation weights specified in Sec.~\ref{sec:snd}.

\section{LSND spectrum sensitivity diagnostics}
\label{app:lsndrobust}
These checks reuse the finite-energy cross sections computed for Sec.~\ref{sec:lsnd} and vary only the folding prescription. The nominal 1~MeV bin sum gives $I_{\rm pair}^{\rm full}=0.253346$ barn and $I_{\rm DC}^{\rm full}=5.36490\times10^{-4}$ barn, yielding a ratio of $59.0285$ in Eq.~\eqref{eq:LSNDratio}. The overall normalization of the proxy spectrum cancels in the ratio, but the spectral shape and the treatment of the endpoint bins still affect the result. Under full containment, we use the exact total transverse dark-Compton cross section in Eq.~\eqref{eq:LSNDfold} and apply the 18--50 MeV cut to the incident dark-photon energy. A cut on the recoil-electron kinetic energy alone defines the separate comparison in Sec.~\ref{sec:lsnd}.

For a local shape test, we use
\begin{equation}
 f_c(E)\propto f(E)\left[1+c\frac{E-34~{\rm MeV}}{16~{\rm MeV}}\right],\qquad c=\pm0.5,
 \label{eq:tilt}
\end{equation}
normalizing back to the nominal proxy weight in the selected window. Energy-axis tests use either
$f(E-\Delta E)$ with $\Delta E=\pm5$ MeV or
$f(E/\lambda_E)/\lambda_E$ with $\lambda_E=0.95,1.05$. These deliberately chosen changes are not
uncertainties inferred from the published LSND spectrum or its moments. We also test a flat
window spectrum. Quadrature tests use linear interpolation of the proxy and shape-preserving
cubic interpolation of the cross sections on the continuous interval $[18,50]$ MeV.
The results are summarized in Table~\ref{tab:lsndstress}.
\begin{table}[htbp]
 \centering
 \caption{LSND full-containment pair-to-Compton ratios from prescribed folding tests at $M=1$ MeV.
 Ranges group specified alternatives and are not confidence or theory-error intervals.}
 \label{tab:lsndstress}
 \begin{tabular}{lr}
 \toprule
 Folding prescription & Ratio\\
 \midrule
 Nominal 1~MeV bin sum & 59.03\\
 Window tilt, $c=\pm0.5$ [Eq.~\eqref{eq:tilt}] & 56.25--60.93\\
 Energy shift, $\Delta E=\pm5$ MeV & 57.14--60.62\\
 Energy rescaling, $\lambda_E=0.95,1.05$ & 58.57--59.38\\
 Midpoint quadrature, steps 0.5--4 MeV & 58.67--58.75\\
 Flat window spectrum & 48.60\\
 \bottomrule
 \end{tabular}
\end{table}

The continuous-window quadratures differ slightly from the nominal endpoint-bin convention;
this is a binning diagnostic, not an improvement to the source simulation. More generally,
for any nonnegative spectrum with nonzero weight in the selected window, the folded ratio is a
positive weighted average of the local XCOM-normalized pair-to-Compton ratio. With the cross sections
used here its extrema in the window are about 30.5 and 71.1, independently of the source shape.
This brackets the interaction comparison within the adopted cross-section model, not an absolute
signal yield. Neither the two source moments nor the tests above fix the true low-energy tail,
containment, angular acceptance, or reconstruction/PID efficiencies; those remain limitations of
a detector-level reinterpretation.


\begin{thebibliography}{99}
\addtolength{\itemsep}{-1.5pt}
\bibitem{BertoneHooperSilk} G.~Bertone, D.~Hooper and J.~Silk, ``Particle dark matter: Evidence, candidates and constraints,'' Phys. Rept. \textbf{405}, 279 (2005).

\bibitem{EssigSnowmass} R.~Essig \textit{et al.}, ``Working Group Report: New Light Weakly Coupled Particles,'' in \textit{Community Summer Study 2013: Snowmass on the Mississippi}, arXiv:1311.0029.

\bibitem{DarkSectors2016} J.~Alexander \textit{et al.}, ``Dark Sectors 2016 Workshop: Community Report,'' arXiv:1608.08632.

\bibitem{Okun} L.~B.~Okun, ``Limits on electrodynamics: paraphotons?,'' Sov. Phys. JETP \textbf{56}, 502 (1982) [Zh. Eksp. Teor. Fiz. \textbf{83}, 892 (1982)].

\bibitem{Holdom} B.~Holdom, ``Two $U(1)$'s and $\epsilon$ charge shifts,'' Phys. Lett. B \textbf{166}, 196 (1986).

\bibitem{DPReview} M.~Fabbrichesi, E.~Gabrielli and G.~Lanfranchi,
\textit{The Physics of the Dark Photon}, SpringerBriefs in Physics
(Springer, Cham, 2021).

\bibitem{CaputoEssig2026} A.~Caputo and R.~Essig, ``The Dark Photon: a 2026 Perspective,'' arXiv:2603.08430.

\bibitem{deNivervillePospelovRitz} P.~deNiverville, M.~Pospelov and A.~Ritz, ``Observing a light dark matter beam with neutrino experiments,'' Phys. Rev. D \textbf{84}, 075020 (2011).

\bibitem{BatellPospelovRitz} B.~Batell, M.~Pospelov and A.~Ritz, ``Exploring portals to a hidden sector through fixed targets,'' Phys. Rev. D \textbf{80}, 095024 (2009).

\bibitem{BjorkenEssig} J.~D.~Bjorken, R.~Essig, P.~Schuster and N.~Toro, ``New fixed-target experiments to search for dark gauge forces,'' Phys. Rev. D \textbf{80}, 075018 (2009).

\bibitem{Caputo2021} A.~Caputo, A.~J.~Millar, C.~A.~J.~O'Hare and E.~Vitagliano, ``Dark photon limits: A handbook,'' Phys. Rev. D \textbf{104}, 095029 (2021).

\bibitem{Beacham2019} J.~Beacham \textit{et al.}, ``Physics Beyond Colliders at CERN: Beyond the Standard Model Working Group Report,'' J. Phys. G \textbf{47}, 010501 (2020).

\bibitem{AntelFIPs} C.~Antel \textit{et al.}, ``Feebly-interacting particles: FIPs 2022 Workshop Report,'' Eur. Phys. J. C \textbf{83}, 1122 (2023).

\bibitem{FASEROrigin} J.~L.~Feng, I.~Galon, F.~Kling and S.~Trojanowski, ``ForwArd Search ExpeRiment at the LHC,'' Phys. Rev. D \textbf{97}, 035001 (2018).

\bibitem{SNDJINST} G.~Acampora \textit{et al.} [SND@LHC Collaboration], ``SND@LHC: the scattering and neutrino detector at the LHC,'' JINST \textbf{19}, P05067 (2024).

\bibitem{FPFReport} L.~A.~Anchordoqui \textit{et al.}, ``The Forward Physics Facility: Sites, experiments, and physics potential,'' Phys. Rept. \textbf{968}, 1 (2022).

\bibitem{FASERDarkPhoton2024} H.~Abreu \textit{et al.} [FASER Collaboration], ``Search for dark photons with the FASER detector at the LHC,'' Phys. Lett. B \textbf{848}, 138378 (2024).

\bibitem{McDermott}
S.~D.~McDermott, H.~H.~Patel and H.~Ramani,
``Dark photon decay beyond the Euler-Heisenberg limit,''
Phys. Rev. D \textbf{97}, 073005 (2018).

\bibitem{PospelovTsai}
M.~Pospelov and Y.-D.~Tsai,
``Light scalars and dark photons in Borexino and LSND experiments,''
Phys. Lett. B \textbf{785}, 288 (2018).
\bibitem{ChangSN}
J.~H.~Chang, R.~Essig and S.~D.~McDermott,
``Revisiting Supernova 1987A Constraints on Dark Photons,''
JHEP \textbf{01}, 107 (2017).
\bibitem{HardyLasenby}
E.~Hardy and R.~Lasenby,
``Stellar cooling bounds on new light particles: plasma mixing effects,''
JHEP \textbf{02}, 033 (2017).
\bibitem{Caputo2026}
A.~Caputo, J.~Park and S.~Yun,
``Heavy dark photon handbook: Cosmological and astrophysical bounds,''
Phys. Rev. D \textbf{113}, 075001 (2026).
\bibitem{XuZhou2026}
X.-J.~Xu and B.~Zhou,
``Dark photons in the early universe: from thermal production to cosmological constraints,''
JHEP \textbf{08}, 021 (2026).

\bibitem{BetheHeitler} H.~Bethe and W.~Heitler, ``On the stopping of fast particles and on the creation of positive electrons,'' Proc. R. Soc. Lond. A \textbf{146}, 83 (1934).

\bibitem{Tsai} Y.-S.~Tsai, ``Pair production and bremsstrahlung of charged leptons,'' Rev. Mod. Phys. \textbf{46}, 815 (1974);
Erratum \textbf{49}, 421 (1977).

\bibitem{SNDpaper} Y.~G.~Kim, K.~Y.~Lee and S.-h.~Nam,
``Novel search for light dark photon in the forward experiments at the LHC,''
Eur. Phys. J. C \textbf{84}, 1050 (2024).

\bibitem{XCOM}
M.~J.~Berger, J.~H.~Hubbell, S.~M.~Seltzer, J.~Chang, J.~S.~Coursey,
R.~Sukumar, D.~S.~Zucker and K.~Olsen,
\textit{XCOM: Photon Cross Sections Database}, NIST Standard Reference Database 8,
Version 1.5 (2010), doi:10.18434/T48G6X.

\bibitem{Yao2023CMS} Y.~Yao, ``Search for low mass dark photon radiated from a muon in Proton-Proton collisions at $\sqrt{s}=13$ TeV using the CMS detector,'' Ph.D. thesis, University of California, Davis (2023), \url{https://escholarship.org/uc/item/8pf8k4gs}.

\bibitem{IvanovMelnikov} D.~Yu.~Ivanov and K.~Melnikov,
``Lepton pair production by a high energy photon in a strong electromagnetic field,''
Phys. Rev. D \textbf{57}, 4025 (1998).

\bibitem{LandauPomeranchuk}
L.~D.~Landau and I.~Ya.~Pomeranchuk,
``The limits of applicability of the theory of bremsstrahlung by electrons and of the creation
of pairs at large energies,''
Dokl. Akad. Nauk SSSR \textbf{92}, 535 (1953);
``Electron-cascade processes at ultra-high energies,''
Dokl. Akad. Nauk SSSR \textbf{92}, 735 (1953).

\bibitem{Migdal}
A.~B.~Migdal,
``Bremsstrahlung and pair production in condensed media at high energies,''
Phys. Rev. \textbf{103}, 1811 (1956).

\bibitem{KleinLPM}
S.~Klein,
``Suppression of bremsstrahlung and pair production due to environmental factors,''
Rev. Mod. Phys. \textbf{71}, 1501 (1999).

\bibitem{AGMZ2002}
P.~Aurenche, F.~Gelis, G.~D.~Moore and H.~Zaraket,
``Landau--Pomeranchuk--Migdal resummation for dilepton production,''
JHEP \textbf{12}, 006 (2002).

\bibitem{Suryanarayana}
S.~V.~Suryanarayana,
``Virtual photon emission from a quark-gluon plasma,''
Phys. Rev. C \textbf{76}, 044903 (2007).

\bibitem{CleryKimusTytgat2026}
S.~Cl\'ery, J.~Kimus and M.~H.~G.~Tytgat,
``Asymmetric reheating of dark QED,'' arXiv:2605.09686 (2026).

\bibitem{BlinovCascade}
N.~Blinov, P.~J.~Fox, K.~J.~Kelly, P.~A.~N.~Machado and R.~Plestid,
``Dark fluxes from electromagnetic cascades,''
JHEP \textbf{07}, 022 (2024).

\bibitem{InanKisselev}
S.~C.~\.{I}nan and A.~V.~Kisselev,
``Search for invisible dark photon in $\gamma e$ scattering at future lepton colliders,''
Eur. Phys. J. C \textbf{82}, 592 (2022).

\bibitem{LSNDElastic}
L.~B.~Auerbach \textit{et al.} [LSND Collaboration],
``Measurement of electron-neutrino electron elastic scattering,''
Phys. Rev. D \textbf{63}, 112001 (2001).

\bibitem{LSNDPi0}
L.~B.~Auerbach \textit{et al.} [LSND Collaboration],
``Search for $\pi^0\to\nu_\mu\bar\nu_\mu$ decays in the LSND detector,''
Phys. Rev. Lett. \textbf{92}, 091801 (2004).

\bibitem{LSNDDetector}
C.~Athanassopoulos \textit{et al.} [LSND Collaboration],
``The liquid scintillator neutrino detector and LAMPF neutrino source,''
Nucl. Instrum. Meth. A \textbf{388}, 149 (1997).

\bibitem{EPOSLHC}
T.~Pierog, Iu.~Karpenko, J.~M.~Katzy, E.~Yatsenko and K.~Werner,
``EPOS LHC: Test of collective hadronization with data measured at the CERN Large Hadron Collider,''
Phys. Rev. C \textbf{92}, 034906 (2015).

\bibitem{FORESEE}
F.~Kling and S.~Trojanowski,
``Forward experiment sensitivity estimator for the LHC and future hadron colliders,''
Phys. Rev. D \textbf{104}, 035012 (2021).

\bibitem{KlingNevay}
F.~Kling and L.~J.~Nevay,
``Forward neutrino fluxes at the LHC,''
Phys. Rev. D \textbf{104}, 113008 (2021).

\bibitem{SNDTP}
C.~Ahdida \textit{et al.} [SND@LHC Collaboration],
``SND@LHC - Scattering and Neutrino Detector at the LHC,''
CERN-LHCC-2021-003, LHCC-P-016 (2021).

\bibitem{SNDNoMuon}
D.~Abbaneo \textit{et al.} [SND@LHC Collaboration],
``Observation of Collider Neutrinos without Final State Muons with the SND@LHC Experiment,''
Phys. Rev. Lett. \textbf{134}, 231802 (2025).

\bibitem{Sakharov}
A.~D.~Sakharov,
``Interaction of the electron and the positron in pair production,''
Zh. Eksp. Teor. Fiz. \textbf{18}, 631 (1948);
Sov. Phys. Usp. \textbf{34}, 375 (1991).

\end{thebibliography}
\end{document}